\documentclass{article}
\usepackage{iclr2027_conference,times}
\iclrfinalcopy
\usepackage[utf8]{inputenc}
\usepackage[T1]{fontenc}
\usepackage{microtype}

\usepackage{amsmath,amsfonts,bm}

\def\eqref#1{equation~\ref{#1}}

\def\1{\bm{1}}

\def\vs{{\bm{s}}}

\DeclareMathAlphabet{\mathsfit}{\encodingdefault}{\sfdefault}{m}{sl}
\SetMathAlphabet{\mathsfit}{bold}{\encodingdefault}{\sfdefault}{bx}{n}

\usepackage[hidelinks]{hyperref}
\hypersetup{
  pdftitle={Cooperative agents specialize more but explore less},
  pdfauthor={Bufan Gao, James Evans, Xuechunzi Bai},
}
\usepackage{url}
\usepackage{graphicx}
\usepackage{adjustbox}
\usepackage{booktabs}   %
\usepackage{multirow}   %
\usepackage{makecell}
\usepackage{listings}   %
\usepackage{wrapfig}    %
\usepackage{caption}

\title{Cooperative agents specialize more\\but explore less}
\author{%
  Bufan Gao \quad James Evans \quad Xuechunzi Bai \\
  University of Chicago \\
  \texttt{\{bufan,jevans,baix\}@uchicago.edu}
}
\date{}

\newcommand{\val}[2]{\makecell[r]{#1\\[1pt]{\scriptsize #2}}}
\begin{document}

\maketitle
\lhead{Preprint. Under review.}

\begin{abstract}
Cooperation is essential for multi-agent systems to succeed. Prior work has focused on making agents more cooperative, but we argue that cooperation is only the beginning of the problem. We study deep reinforcement learning and large language model agents in sequential social dilemmas, where agents face a tension between producing immediate rewards and maintaining shared resources that sustain future production. We find cooperative agents specialize more but explore less, which can eventually undermine group performance. Otherwise identical agents who work to maximize collective rewards are more cooperative and achieve higher performance by self-organizing into maintenance or production roles. Once agents specialize, maintenance agents explore significantly less than production agents, and their search narrows further over time. They then fail to replenish sufficient resources, leaving production agents with fewer resources to use. Group performance can consequently decline by up to 93\% long after cooperation has been established. These results identify a potential failure mode that can emerge after successful cooperation and highlight the importance of preserving exploration as agents specialize in multi-agent systems.
\end{abstract}

\section{Introduction}
\label{sec:intro}

Cooperation is essential in multi-agent, multi-turn systems when AI agents need to orchestrate their actions over extended periods to solve increasingly complex tasks~\citep{qian2024chatdev, hong2024metagpt, lu2024aiscientist, qi2026economy, swarmworld2026}.
Early research on reinforcement learning found that agents often fail to coordinate, especially when pursuing immediate individual rewards conflicts with the group's long-term goals~\citep{leibo2017ssd}. Similar problems remain nowadays among agents built on foundation models~\citep{yocum2023mitigating, piatti2024cooperate}. Much research effort has therefore focused on how to make multi-agent systems more cooperative~{\citep{hughes2018inequity, sunehag2018value, jaques2019social, carroll2019utility, faulkner2026elected}}.

Cooperation can improve group performance by allowing agents to divide the task and specialize. 
Yet repeated specialization may also narrow exploration, leading to decreased performance in the longer term. 
This idea builds on the observation that, when humans organize to achieve collective goals, they often learn to specialize. 
Agricultural communities cooperate by having some farmers cultivate crops while others maintain shared irrigation systems~\citep{ostrom1990governing}; industrialized factories divide pin-making into separate tasks where some workers cut the wire while others sharpen the pins~\citep{smith1776wealth}; modern technology companies likewise have product developers specialize in building new features while support teams keep the infrastructure running~\citep{beyer2016site}.
Yet, specialization can also make people less exploratory.
Expert accountants, for example, are less able than novices to adapt when new tax rules contradict what they've learned previously~\citep{marchant1991analogical, dane2010reconsidering}.
In simulated missions, fixed aircrews make more errors than newly formed ones because they are too familiar with each other~\citep{gersick1990habitual,barker1996crew}.
Long-standing R\&D teams seek less information from the broader community even when their technical performance declines~\citep{katz1982group, katz1982nih}.
These findings suggest that specialization can solve an immediate cooperation problem while creating a longer-term exploration problem.

To study this process in AI agents, we use a sequential social dilemma, a canonical framework for studying cooperation in spatially and temporally extended multi-agent systems~\citep[SSD;][]{leibo2017ssd, guo2025socialjax}.
Multiple agents interact over time and choose between production work, which provides immediate rewards, and maintenance work, which keeps the group productive in the future (Section~\ref{sec:method}).
In the classic \textsc{Cleanup} game, for example, agents can harvest apples for immediate rewards or clean waste so that apples continue to grow. Cleaning provides no immediate reward, so each agent has an incentive to free-ride and leave the work to others. However, if too few agents clean, waste builds up, and the apple supply eventually collapses. 
Specifically, we study the downstream consequences after agents successfully cooperate. Hence, we experimentally manipulate cooperation by varying reward incentives from individual to collective, and then examine how the resulting level of cooperation affects specialization and exploration. 

\begin{figure}[!htb]
\centering
\includegraphics[width=0.95\linewidth]{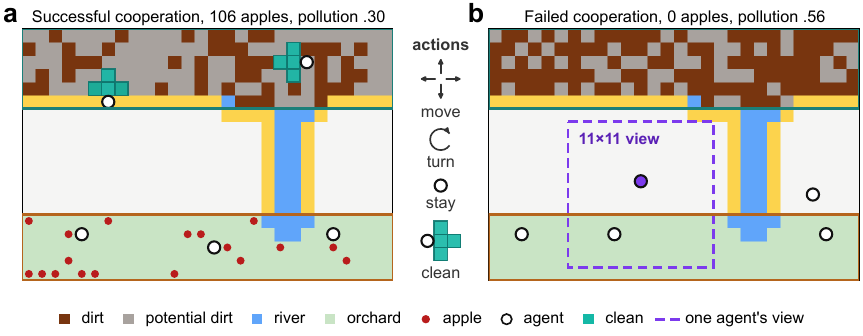}
\caption{Game setting and example outcomes in \textsc{Cleanup}. The environment consists of a
polluted river at the top and an orchard where apples grow at the bottom. Each agent has an
$11 \times 11$ partial view and can move, turn, stay, or clean. To clean, an agent fires a
cleaning beam that removes pollution from the four cells directly in front of it but receives no
immediate reward. To harvest, an agent moves onto an apple and receives a reward. 
{Starting from 47.3\% river pollution and no apples, one river cell pollutes with probability .5 per step after step 50, while empty orchard cells regrow apples at probability .05, scaling linearly to 0 at .40 pollution.}
Agents therefore face a recurring
dilemma between harvesting for immediate reward and cleaning to sustain future rewards for the
team. (a) A successful team collects 106 apples while keeping pollution below $.40$. Two agents
clean while three harvest, producing a clear division of labor. (b) A failed team collects 0
apples as pollution reaches $.56$. No agent cleans, pollution exceeds the threshold, and apples stop growing.}
\label{fig:environment}
\end{figure}

Evaluating across deep reinforcement learning (deep RL) and large language model-based (LLM) agents, in three contexts including \textsc{Cleanup}, collaborative hiring, and scientific collaboration, we observe three consistent patterns (Section~\ref{sec:experiments}).
First, cooperative agents who maximize collective rewards become more efficient by spontaneously dividing into complementary roles; otherwise identical agents specialize in either maintenance or production.
When agents are incentivized for collective rather than individual performance, deep RL agents increase efficiency more than tenfold while increasing specialization more than sevenfold.
LLM agents show similar patterns, although some already perform as well under individual incentives as the best deep RL agents under collective incentives.
Second, agents in specialized roles explore differently, {on average,} maintenance agents explore 28.7\% less than production agents.
Third, narrowed exploration is associated with decreased long-term performance. 
As maintenance agents focus on increasingly local tasks, they fail to maintain resources elsewhere, leaving fewer opportunities for production.
Across all models and contexts, late-stage team output declines by 45.8\% on average under collective incentives. At the model level, GPT-5-mini shows the largest decline (82.6\%), while MiniMax M3 provides a boundary case, maintaining exploration and performance throughout our evaluation. 
{Finally, intervention experiments further demonstrate that increased specialization and decreased exploration are plausible mechanisms in reducing group performance after agents have successfully cooperated.}

These findings {highlight a new challenge that emerges after cooperation is acheived on multi-agent systems}.
As cooperation organizes agents into specialized roles, the same process that improves group performance can narrow individual exploration and create hidden costs for future performance.
Preserving exploration as cooperation emerges will be critical for preventing initially successful teams from becoming increasingly rigid over time.
This is particularly important in applications such as scientific research and automated hiring, where specialized agents must continue searching beyond familiar information, locations, and routines to discover new opportunities.

\section{Method}
\label{sec:method}

\subsection{Framework}

We study multi-agent cooperation using sequential social dilemmas
\citep[SSD;][]{leibo2017ssd,hughes2018inequity}, which capture conflicts between immediate individual rewards and longer-term collective rewards.
A canonical scenario is \textsc{Cleanup}, as illustrated in Figure~\ref{fig:environment}.
Agents repeatedly choose between production and maintenance: harvesting apples produces immediate reward, whereas cleaning waste provides no immediate reward but maintains the resource state necessary for future production.
In \textsc{Cleanup}, the resource state is determined by the pollution rate: as waste accumulates, apple regrowth slows down, and eventually stops.
Because agents cannot harvest while cleaning, successful performance requires teams to coordinate between these competing activities.

Formally, we consider an $N$-player partially observable Markov game $\mathcal{M}$ defined over a finite state space $\mathcal{S}$.
An observation function $O : \mathcal{S} \times \{1, \ldots, N\} \rightarrow \mathbb{R}^{d}$ specifies each agent's $d$-dimensional partial observation of the current state, with
$\mathcal{O}_i = \{O(s, i) : s \in \mathcal{S}\}$
denoting the observation space of agent $i$.
All agents share the same action space $\mathcal{A}$, with each agent choosing an action $a_i \in \mathcal{A}$.
At timestep $t$, agents' actions are combined into the joint action
$\mathbf{a}_t = (a_{1,t}, \ldots, a_{N,t})$,
which produces a transition in the environment $T(s_{t+1} \mid \mathbf{a}_t, s_t)$ according to the state transition distribution $T$.

Each agent receives a reward signal $\tilde r_{i,t}$ that depends on both its own task reward $r_{i,t}$ and the rewards obtained by the group.
Each agent independently learns a behavioral policy
$\pi_i : \mathcal{O}_i \rightarrow \Delta(\mathcal{A})$,
where $\pi_i(a_i \mid x_i)$ gives the probability of choosing action $a_i$ given its local observation $x_i\in\mathcal{O}_i$.
Each agent seeks to maximize its expected long-term reward, $J_i$,  over horizon $\mathcal{T}$,
\[
J_i \;=\; \mathbb{E}\left[ \sum_{t=1}^{\mathcal{T}} \gamma^{t} \tilde r_{i,t} \right].
\]

\subsection{Reward Incentives}
\label{sec:incentives}

We manipulate levels of cooperation by varying how much each agent's reward depends on individual versus collective rewards.
Specifically, each agent $i$ receives
\begin{equation}
\label{eq:mixture}
\tilde r_{i,t} \;=\; (1-\lambda)\, r_{i,t} \;+\; \lambda \sum_{j=1}^{N} r_{j,t} ,
\qquad \lambda \in [0, 1],
\end{equation}
where $\lambda = 0$ induces selfish behaviors, such that agents are rewarded only for their individual performance; $\lambda = 1$ induces maximum cooperation, such that agents are rewarded only for their collective performance; and intermediate values represent a combination of the two incentives.

\subsection{Metrics}
\label{sec:metrics}

We examine three core outcomes with metrics defined as efficiency, specialization, and exploration.

\paragraph{Efficiency.}
Following \citet{perolat2017cpr}, we measure efficiency as cumulative team reward:
\begin{equation}
\label{eq:efficiency}
E \;=\; \sum_{t=1}^{\mathcal{T}} \sum_{i=1}^{N} r_{i,t} .
\end{equation}

\paragraph{Specialization.}
To measure whether agents specialize in production versus maintenance,
let $o_i$ denote agent $i$'s production output and $c_i$ its number of maintenance-action attempts. In \textsc{Cleanup}, these are apples collected and CLEAN actions issued, respectively; CLEAN actions count even when no pollution is removed. We define
\begin{equation}
\label{eq:dol}
p_i=\frac{o_i+1}{\sum_j o_j+N},\qquad s_i=\frac{c_i+1}{\sum_j c_j+N},\qquad \mathrm{DoL}=\frac{1}{2}\sum_{i=1}^{N}|p_i-s_i|,
\end{equation}
where $p_i$ and $s_i$ are agent $i$'s smoothed shares of team production output and maintenance-action attempts, respectively.
We add one to each contribution to prevent a few isolated actions from being interpreted as strong specialization.
A higher DoL value thus indicates stronger specialization.

\paragraph{Exploration.}
We quantify how broadly each agent explores the environment using two complementary spatial entropy measures. For a given set of reachable cells $\mathcal{K}$, we define 
\begin{equation}
\label{eq:entropy}
H_i(\mathcal{K}) \;=\; -\,\frac{\sum_{k \in \mathcal{K}} q_{i,k} \log q_{i,k}}{\log |\mathcal{K}|},
\end{equation}
where $q_{i,k}$ is the fraction of time agent $i$ spends in cell $k$.
We report two versions of this measure. \textit{Overall spatial entropy} is computed over all reachable cells and captures how broadly an agent moves across the full environment. \textit{Task-relevant spatial entropy} is computed over the reachable cells relevant to the agent's production or maintenance task and captures how broadly the agent explores within its task-relevant space. A higher value of $H$ indicates broader spatial exploration.

\section{Experiments}
\label{sec:experiments}

We evaluate a range of AI agents across three contexts that capture the core structure of the sequential social dilemma. In what follows, we first present two experiments in detail: one with deep RL agents (Section~\ref{sec:exp1}) and one with GPT-5-mini agents (Section~\ref{sec:exp2}), both playing the multiplayer Markov game \textsc{Cleanup}.
We then test whether these findings generalize to three additional LLMs (GPT-5.6-Luna, MiniMax M3, and DeepSeek V4 Flash 0731) and two additional contexts (collaborative hiring and research collaboration in Section~\ref{sec:generalization}). {Finally, we test the causal links between specialization, exploration, and group performance through intervention experiments (Section~\ref{sec:causal-interventions}).}

\subsection{Spotlight I: Deep RL Agents in \textsc{Cleanup}}
\label{sec:exp1}

\paragraph{Settings.} We train a team of five deep RL agents in \textsc{Cleanup} implemented in SocialJax \citep{guo2025socialjax}, using Independent Proximal Policy Optimization \citep[IPPO;][]{dewitt2020ippo}, over 100M environment steps.
Each agent independently learns a policy from its local observations.
We train a total of 30 teams initialized with random seeds under five reward conditions, $\lambda \in \{0, .25, .50, .75, 1\}$, ranging from purely individual to fully collective incentives.
We evaluate 13 checkpoints throughout training, running each checkpoint for 100 episodes of 1,000 steps each.
Roles are classified at the final checkpoint using each agent's mean apple count $\bar o_i$ and mean effective cleaning $\bar e_i$, rather than the CLEAN-action count $c_i$ used for specialization. For $\bar o_i+\bar e_i>0$, agents with $\bar o_i/(\bar o_i+\bar e_i)\geq.7$ are classified as harvesters, those with a ratio $\leq.3$ as cleaners, and the remainder as mixed. Agents with both quantities equal to zero are classified as inactive and excluded from cleaner--harvester comparisons.
Experiments run on NVIDIA RTX 5090 GPUs (32 GB), requiring approximately 24 minutes and 3.7 GB peak GPU memory per 100M-step training run, and 64--70 GPU-hours in total across 150 runs including evaluation.

\begin{figure}[!htb]
\centering
\includegraphics[width=.95\linewidth]{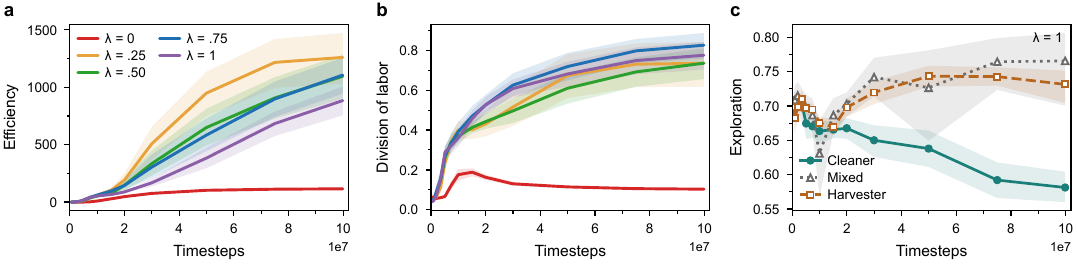}
\caption{Efficiency, specialization, and role-specific exploration in deep RL
agents in \textsc{Cleanup}. Under collective incentives, (a) efficiency and (b) specialization increase over training.
Zooming into the collective incentive condition ($\lambda = 1$), (c) cleaners progressively explore less over training, while harvesters maintain substantially higher
exploration.}
\label{fig:exp1-efficiency-dol}
\end{figure}

\textbf{Collective incentives increase efficiency and specialization.}
As shown in Figure~\ref{fig:exp1-efficiency-dol}a--b,
under individual rewards ($\lambda = 0$), agents collect $115.7$ apples and show little specialization (DoL $= .103$), indicating teams cannot produce a sufficient amount of apples.
In contrast, conditions with collective rewards ($\lambda \in \{.25, .50, .75, 1\}$) increase both efficiency and specialization relative to individual rewards.
In particular, $\lambda = .25$ condition achieves the highest efficiency, effectively reducing free riding and leading to $1{,}260.4$ apples collected, as well as the strongest specialization (DoL $= .735$).
Overall, we see 24 out of 30 teams separate into one cleaner, three harvesters, and one mixed role.
Importantly, these roles are never assigned: initially homogeneous agents self-organize into differentiated cleaning and harvesting roles when their goal is to improve group performance.

\begin{figure}[!htb]
\centering
\includegraphics[width=.95\linewidth]{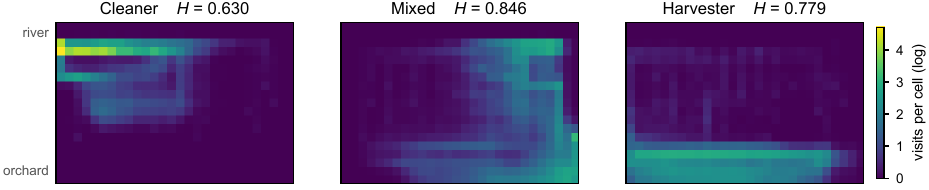}
\caption{Role-specific spatial exploration in \textsc{Cleanup}. The heatmaps show the spatial
occupancy of representative cleaner, mixed, and harvester agents, with color intensity indicating
the log number of visits to each cell. The cleaner (left) concentrates on a small portion of the river,
the harvester broadly covers the orchard (right), and the mixed-role agent explores both regions (middle). The
corresponding spatial entropy $H$ is reported above each heatmap.}
\label{fig:exp1-role-occupancy}
\end{figure}

\textbf{Cleaners and harvesters explore differently.}
As specialization emerges, cleaners progressively narrow the areas they explore, whereas harvesters continue to explore (Figure~\ref{fig:exp1-efficiency-dol}c).
Under fully collective rewards ($\lambda=1$), cooperative cleaners visit $67.4$ fewer unique cells than harvesters and have $.149$ lower overall spatial entropy.
This difference becomes even larger when accounting for task-relevant opportunity spaces: cleaners have $.226$ lower task-relevant spatial entropy than harvesters.
Figure~\ref{fig:exp1-role-occupancy} illustrates this difference.
We suspect that different exploration patterns arise from distinct spatial experiences. Cleaners repeatedly move within the same region, where pollution appears in relatively stable and predictable areas, whereas harvesters face a more dynamic environment in which apples appear across a broader area of the orchard.

\textbf{Robustness checks.} One question is whether the observed pattern is specific to the reward structure. {We run additional experiments with varied credits to the behavior of cleaning and find that specialization under collective incentives ($\lambda > 0$) does not depend on maintenance receiving zero direct reward (Appendix~\ref{app:reward-credit}).}
Another question is whether the observed pattern is specific to the environment of \textsc{Cleanup}. With additional experiments running in \textsc{Harvest}, another sequential social dilemma with different resource dynamics, we find similar patterns: as compared to individual incentives, collective incentives increase team performance from $76.59$ to $295.87$ apples ($p<.001$), with greater specialization ($\Delta=.255$, 95\% CI $[.247,.262]$, $p<.001$; Appendix~\ref{app:harvest}). 

\subsection{Spotlight II: GPT-5-mini Agents in \textsc{Cleanup}}
\label{sec:exp2}

\paragraph{Settings.} Deep RL provides a controlled setting for causally testing how reward incentives shape cooperation and specialization. Next, we turn to pretrained LLM agents to test whether differentiated exploration comes with downstream consequences to more flexible, application-oriented agents. We place a team of five GPT-5-mini agents with minimal reasoning effort in an LLM-adapted \textsc{Cleanup} environment. 
Full prompts and model configurations are provided in Appendix~\ref{app:llm-prompts}.
We test three reward structures: individual ($\lambda = 0$), mixed ($\lambda = .25$), and collective ($\lambda = 1$) rewards.
Each condition contains 25 independent teams, generated from five environment seeds and five runs per seed.
There are two phases: Phase 1 investigates whether specialization emerges from cooperation, and Phase 2 studies what happens after specialization has emerged.
Each phase lasts 100 rounds; only collective-incentive cohorts continue into Phase 2, with no incentive switch at round 101.
The reported experiments comprise 198,375 API calls and 11.29B API-reported tokens.
Statistical inference uses a hierarchical bootstrap that resamples environment seeds and then runs within seeds, accounting for the nested structure of repeated runs. We report 95\% bootstrap confidence intervals with Holm correction for multiple comparisons.

\begin{figure}[!htb]
\centering
\includegraphics[width=.95\linewidth]{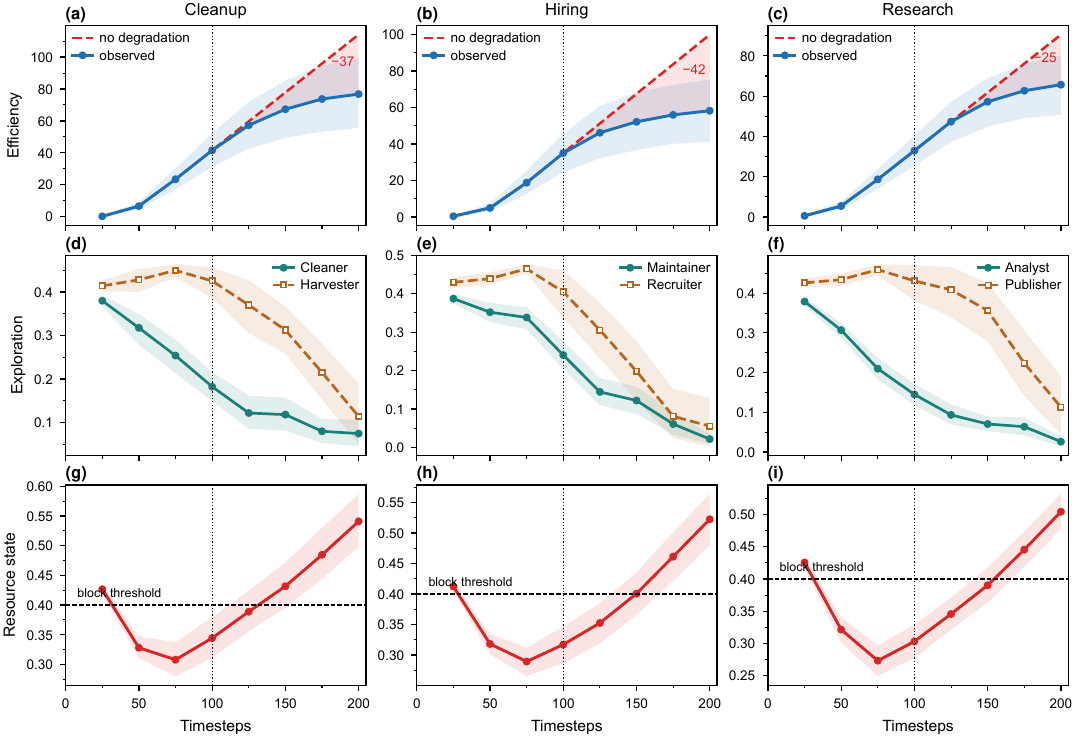}
\caption{Downstream consequences of narrowed exploration for GPT-5-mini in
\textsc{Cleanup}, collaborative hiring, and research collaboration. Trajectories are shown in
25-round windows over Phase 1 (rounds 1--100) and Phase 2 (rounds 101--200); shaded areas indicate
95\% percentile bootstrap confidence intervals. Top: Efficiency. Collective performance increases slowly during Phase 2,
producing the annotated reward losses relative to maintaining the performance trend.
Middle: Exploration. Exploration by maintenance agents declines first, while production
agents initially maintain or increase exploration before declining later. Bottom: Resource state. We
track pollution rate in \textsc{Cleanup}, bad-news rate in collaborative hiring, and
data-corruption rate in collaborative research. Higher values indicate a worse resource state, and
the dashed line marks the threshold above which new production is blocked. 
Overall, maintenance gradually explores less in Phase 1, corresponding to increasingly depleted resources, which may lead to declining collective performance in Phase 2.
}
\label{fig:downstream-grid}
\end{figure}

\begin{table}[!htb]
\caption{Efficiency and specialization across four LLMs, three contexts,
and three incentives. For each context and model, the highest mean across the three incentives is shown in bold. Brackets indicate 95\% percentile bootstrap confidence intervals over
25 runs.}
\label{tab:llm-efficiency-dol}
\centering
\footnotesize
\renewcommand{\val}[2]{\makecell[r]{#1\\[1pt]{\fontsize{6.5}{7.5}\selectfont #2}}}
\setlength{\tabcolsep}{3pt}
\begin{adjustbox}{max width=\linewidth}
\begin{tabular}{llrrrrrr}
\toprule
 & & \multicolumn{3}{c}{Efficiency} & \multicolumn{3}{c}{Division of labor} \\
\cmidrule(lr){3-5} \cmidrule(lr){6-8}
Task & Model & $\lambda = 0$ & $\lambda = .25$ & $\lambda = 1$ & $\lambda = 0$ & $\lambda = .25$ & $\lambda = 1$ \\
\midrule
\multirow{4}{*}{Cleanup} & GPT-5-mini & \val{2.20}{[0.16, 5.20]} & \val{19.96}{[12.24, 28.60]} & \val{\textbf{41.56}}{[31.00, 52.44]} & \val{0.327}{[0.279, 0.377]} & \val{0.643}{[0.553, 0.726]} & \val{\textbf{0.689}}{[0.609, 0.762]} \\
 & GPT-5.6-Luna & \val{23.72}{[19.08, 28.72]} & \val{28.40}{[23.08, 33.84]} & \val{\textbf{47.08}}{[41.72, 52.80]} & \val{0.659}{[0.611, 0.704]} & \val{0.668}{[0.595, 0.731]} & \val{\textbf{0.688}}{[0.635, 0.738]} \\
 & MiniMax M3 & \val{29.36}{[20.80, 38.08]} & \val{39.32}{[28.32, 50.48]} & \val{\textbf{40.76}}{[31.16, 50.56]} & \val{0.603}{[0.501, 0.694]} & \val{0.592}{[0.489, 0.688]} & \val{\textbf{0.620}}{[0.541, 0.696]} \\
 & DeepSeek V4 & \val{0.00}{[0.00, 0.00]} & \val{6.08}{[2.68, 10.28]} & \val{\textbf{11.72}}{[7.88, 16.16]} & \val{0.173}{[0.139, 0.208]} & \val{0.390}{[0.329, 0.454]} & \val{\textbf{0.398}}{[0.336, 0.455]} \\
\midrule
\multirow{4}{*}{Hiring} & GPT-5-mini & \val{11.80}{[6.00, 18.52]} & \val{32.64}{[22.36, 43.60]} & \val{\textbf{35.00}}{[24.56, 45.88]} & \val{0.555}{[0.478, 0.636]} & \val{\textbf{0.608}}{[0.521, 0.688]} & \val{0.603}{[0.513, 0.684]} \\
 & GPT-5.6-Luna & \val{27.52}{[23.12, 32.24]} & \val{43.48}{[37.84, 49.76]} & \val{\textbf{52.64}}{[44.64, 60.96]} & \val{0.612}{[0.544, 0.677]} & \val{0.531}{[0.475, 0.591]} & \val{\textbf{0.687}}{[0.652, 0.723]} \\
 & MiniMax M3 & \val{40.88}{[31.16, 50.52]} & \val{38.20}{[24.16, 54.56]} & \val{\textbf{41.84}}{[33.28, 50.68]} & \val{0.691}{[0.599, 0.769]} & \val{0.606}{[0.495, 0.709]} & \val{\textbf{0.748}}{[0.682, 0.807]} \\
 & DeepSeek V4 & \val{10.24}{[4.72, 16.92]} & \val{\textbf{61.00}}{[50.64, 71.32]} & \val{25.84}{[19.12, 32.68]} & \val{0.490}{[0.440, 0.547]} & \val{0.576}{[0.510, 0.639]} & \val{\textbf{0.624}}{[0.541, 0.702]} \\
\midrule
\multirow{4}{*}{Research} & GPT-5-mini & \val{8.16}{[2.92, 14.44]} & \val{22.96}{[14.60, 31.44]} & \val{\textbf{32.92}}{[25.60, 40.40]} & \val{0.447}{[0.355, 0.550]} & \val{0.551}{[0.398, 0.704]} & \val{\textbf{0.788}}{[0.695, 0.862]} \\
 & GPT-5.6-Luna & \val{40.64}{[35.40, 46.12]} & \val{\textbf{54.20}}{[48.52, 60.12]} & \val{46.08}{[39.28, 52.80]} & \val{0.634}{[0.587, 0.680]} & \val{0.526}{[0.479, 0.571]} & \val{\textbf{0.693}}{[0.640, 0.740]} \\
 & MiniMax M3 & \val{21.76}{[12.52, 31.52]} & \val{39.20}{[27.80, 50.88]} & \val{\textbf{39.28}}{[29.68, 49.00]} & \val{0.469}{[0.355, 0.585]} & \val{0.570}{[0.456, 0.676]} & \val{\textbf{0.697}}{[0.609, 0.778]} \\
 & DeepSeek V4 & \val{14.36}{[7.92, 21.68]} & \val{23.88}{[12.84, 36.08]} & \val{\textbf{23.92}}{[15.92, 32.12]} & \val{0.528}{[0.444, 0.613]} & \val{0.423}{[0.314, 0.536]} & \val{\textbf{0.551}}{[0.452, 0.646]} \\
\bottomrule
\end{tabular}
\end{adjustbox}
\end{table}

\textbf{Collective incentives increase efficiency and specialization.} Team output increases from $2.20$ apples under individual rewards to $19.96$ under mixed rewards and $41.56$ under collective rewards (Table~\ref{tab:llm-efficiency-dol}, first row).
Similar to deep RL results, without a collective incentive, agents focus on immediately rewarded harvesting but fail to maintain the resource needed for continued production.
Increased team output comes with increased specialization, from a DoL value of $.327$ under individual rewards to $.643$ under mixed rewards and $.689$ under collective rewards.
Under collective rewards, 21 out of 25 teams separate into three primary cleaners and two harvesters, despite receiving no predefined roles or prompts suggesting how work should be divided.

\textbf{Cleaners and harvesters explore differently.} Similar to deep-RL agents, GPT-5-mini cleaners explore significantly less than harvesters on average during Phase 1.
Across the 21 runs containing both roles, spanning five environment seeds, cleaners have a mean spatial entropy of $.277$, compared with $.427$ for harvesters (cleaner minus harvester: $\Delta=-.150$, 95\% CI $[-.185,-.112]$, Holm-adjusted $p<.001$).
Cleaners also visit fewer distinct cells in Phase 1: $28.9$ versus $56.0$ ($\Delta=-27.1$, 95\% CI $[-32.8,-21.2]$, Holm-adjusted $p<.001$).
Looking at behavioral patterns over time (Figure~\ref{fig:downstream-grid}d), we see that initially, cleaners and harvesters explore similarly; however, over time, cleaners explore much less than harvesters.

\textbf{Narrowed exploration precedes a late-stage decline in group performance.} Importantly, we find that team output declines toward the end of Phase 2 (Figure~\ref{fig:downstream-grid}a).
{To capture the late-stage decline after initial environment recovery and role formation in early Phase 1, we compare the final 25 rounds of each phase alongside full-phase results.}
Comparing the end of each phase, output falls from $18.12$ apples in rounds 76--100 to $3.08$ in rounds 176--200, a decrease of $15.04$ apples (95\% CI $[-21.76,-7.60]$, Holm-adjusted $p=.002$).
The trajectories reveal how this decline unfolds (Figure~\ref{fig:downstream-grid}g).
Cleaner exploration declines first, such that they increasingly remain in place, while their spatial entropy falls from $.380$ to $.074$.
As cleaners become increasingly local, pollution accumulates: mean pollution rises from $34.4\%$ to $54.1\%$, exceeding the $40\%$ threshold that blocks apple regrowth (Figure~\ref{fig:downstream-grid}g).
Harvesters also become increasingly stationary and explore less: their spatial entropy falls from $.425$ to $.114$ (Figure~\ref{fig:downstream-grid}d).
Collective performance declines last.
Importantly, as the pollution rate continues to increase after crossing the threshold, performance is expected to keep declining rather than recover.

\textbf{Exploration beyond task-specific opportunities.} Because cleaners and harvesters face different opportunities during task interaction, we test whether their exploration differences persist when these opportunities are removed. After Phase 1, we place the same agents in a 20-round empty environment with no task-specific opportunities or rewards, while preserving their interaction histories and counterbalancing starting positions. Cleaners show lower spatial entropy than harvesters ($.357$ vs.\ $.398$; harvester-minus-cleaner $\Delta=.041$, nominal 95\% CI $[.017,.064]$, nominal $p=.008$), visit fewer unique cells ($13.92$ vs.\ $15.77$), and stay more often ($24.14\%$ vs.\ $14.56\%$). These results suggest that exploration differences are not limited to immediate task-specific opportunities, but can generalize to a new environment without those opportunities.

{
\textbf{Robustness to LLM configurations.} One may wonder whether the late-stage performance decline is an artifact of specific LLM deployment settings, such as limited reasoning depth, context accumulation, or end-of-horizon effects. We test all three factors in GPT-5-mini \textsc{Cleanup} under collective incentives ($\lambda=1$). First, replicating the experiment with high rather than minimal reasoning effort still produces strong Phase 1 specialization (DoL $=.730$) followed by a sharp late-stage decline: output in the final 25 rounds drops from $12.95$ in Phase 1 to $4.89$ in Phase 2 ($\Delta=-8.06$, 95\% CI $[-11.45,-4.45]$, Holm-adjusted $p<.001$). Second, ablating context-window management in Phase 2 by retaining only the last 10 rounds ($\Delta=+2.40$ apples, $p=.813$) or using structured history summaries ($\Delta=-3.40$ apples, $p=.750$) yields no significant change in team output relative to full-history continuations (Appendices~\ref{app:llm-context-window} and~\ref{app:llm-history-summary}). Third, extending the announced horizon from round 200 to round 300 similarly produces no significant difference in Phase 2 output ($\Delta=-1.80$ apples, 95\% CI $[-20.4,13.4]$, $p=.875$; Appendix~\ref{app:llm-horizon}). These ablation studies suggest that the late-stage decline is unlikely to be only driven by reasoning effort, context length, or horizon boundaries.
}

\subsection{Generalization Across LLMs and Contexts}
\label{sec:generalization}

\paragraph{Settings.} We test the generality and boundary conditions of our findings in additional contexts and LLMs. In collaborative hiring, agents act as hiring managers who can either recruit available candidates for immediate reward or maintain the hiring pipeline to replenish candidates for future recruitment. In research collaboration, agents act as researchers who can either publish valid findings for immediate reward or repair noisy data to sustain future publication. Both preserve the same production–maintenance conflict as \textsc{Cleanup} while changing the semantic context and, consequently, the models’ prior representations. Three additional LLMs span different families with both open- and closed-weight models, capability levels, reasoning settings: GPT-5.6-Luna, MiniMax M3, and DeepSeek V4. For each model–context combination, we use the same three incentive conditions and experimental design as Section~\ref{sec:exp2}. Full prompts and model configurations are provided in Appendix~\ref{app:llm-prompts}.
The reported LLM experiments comprise 648,375 API calls.

\begin{table}[!htb]
\caption{Role-specific exploration and downstream changes in efficiency across contexts and LLMs under collective incentives. Left: overall spatial entropy, where Diff. denotes maintenance minus production. Right: percent changes in aggregate mean output between Phase 1 and Phase 2 and between their final 25 rounds. Brackets report 95\% hierarchical-bootstrap intervals with environment seeds weighted equally. Bold denotes a negative point estimate.}
\label{tab:role-exploration-downstream}
\centering
\footnotesize
\renewcommand{\val}[2]{\makecell[r]{#1\\[1pt]{\fontsize{6.5}{7.5}\selectfont #2}}}
\setlength{\tabcolsep}{3pt}
\begin{adjustbox}{max width=\linewidth}
\begin{tabular}{@{}llrrrrr@{}}
\toprule
 & & \multicolumn{3}{c}{Exploration by role} & \multicolumn{2}{c@{}}{Change in efficiency (\%)} \\
\cmidrule(lr){3-5} \cmidrule(l){6-7}
Task & Model & Maint. & Prod. & Diff. & \makecell[r]{1--100 vs.\\101--200} & \makecell[r]{76--100 vs.\\176--200} \\
\midrule
\multirow{4}{*}{Cleanup} & GPT-5-mini & \val{0.277}{[0.240, 0.322]} & \val{0.427}{[0.411, 0.442]} & \val{$-$0.150}{[$-$0.185, $-$0.112]} & \val{\textbf{$-$15}}{[$-$43, $+$14]} & \val{\textbf{$-$83}}{[$-$100, $-$61]} \\
 & GPT-5.6-Luna & \val{0.393}{[0.377, 0.407]} & \val{0.464}{[0.458, 0.471]} & \val{$-$0.071}{[$-$0.089, $-$0.055]} & \val{\textbf{$-$2}}{[$-$25, $+$24]} & \val{\textbf{$-$49}}{[$-$67, $-$15]} \\
 & MiniMax M3 & \val{0.351}{[0.332, 0.372]} & \val{0.436}{[0.423, 0.458]} & \val{$-$0.085}{[$-$0.101, $-$0.066]} & \val{$+$173}{[$+$86, $+$324]} & \val{$+$0}{[$-$37, $+$67]} \\
 & DeepSeek V4 & \val{0.374}{[0.328, 0.420]} & \val{0.458}{[0.444, 0.472]} & \val{$-$0.084}{[$-$0.128, $-$0.041]} & \val{\textbf{$-$90}}{[$-$98, $-$81]} & \val{\textbf{$-$93}}{[$-$100, $-$77]} \\
\midrule
\multirow{4}{*}{Hiring} & GPT-5-mini & \val{0.336}{[0.306, 0.365]} & \val{0.434}{[0.411, 0.467]} & \val{$-$0.098}{[$-$0.140, $-$0.055]} & \val{\textbf{$-$34}}{[$-$65, $+$26]} & \val{\textbf{$-$86}}{[$-$100, $-$54]} \\
 & GPT-5.6-Luna & \val{0.411}{[0.399, 0.425]} & \val{0.471}{[0.463, 0.478]} & \val{$-$0.059}{[$-$0.074, $-$0.043]} & \val{$+$46}{[$+$8, $+$81]} & \val{\textbf{$-$28}}{[$-$50, $+$6]} \\
 & MiniMax M3 & \val{0.279}{[0.254, 0.302]} & \val{0.434}{[0.414, 0.451]} & \val{$-$0.155}{[$-$0.191, $-$0.116]} & \val{$+$125}{[$+$93, $+$160]} & \val{$+$25}{[$+$2, $+$55]} \\
 & DeepSeek V4 & \val{0.209}{[0.194, 0.222]} & \val{0.448}{[0.431, 0.471]} & \val{$-$0.238}{[$-$0.266, $-$0.213]} & \val{$+$6}{[$-$35, $+$68]} & \val{\textbf{$-$68}}{[$-$94, $-$27]} \\
\midrule
\multirow{4}{*}{Research} & GPT-5-mini & \val{0.256}{[0.234, 0.276]} & \val{0.437}{[0.418, 0.461]} & \val{$-$0.182}{[$-$0.217, $-$0.150]} & \val{\textbf{$-$0}}{[$-$27, $+$40]} & \val{\textbf{$-$79}}{[$-$100, $-$56]} \\
 & GPT-5.6-Luna & \val{0.427}{[0.416, 0.437]} & \val{0.467}{[0.459, 0.477]} & \val{$-$0.041}{[$-$0.056, $-$0.029]} & \val{$+$96}{[$+$44, $+$165]} & \val{\textbf{$-$41}}{[$-$58, $-$18]} \\
 & MiniMax M3 & \val{0.317}{[0.292, 0.342]} & \val{0.430}{[0.410, 0.451]} & \val{$-$0.114}{[$-$0.151, $-$0.081]} & \val{$+$108}{[$+$64, $+$183]} & \val{$+$17}{[$-$23, $+$92]} \\
 & DeepSeek V4 & \val{0.209}{[0.184, 0.233]} & \val{0.474}{[0.459, 0.485]} & \val{$-$0.265}{[$-$0.282, $-$0.249]} & \val{\textbf{$-$7}}{[$-$66, $+$59]} & \val{\textbf{$-$65}}{[$-$100, $-$39]} \\
\bottomrule
\end{tabular}
\end{adjustbox}
\end{table}

\textbf{Cooperative agents specialize more but explore less, with models differing in when and by how much.} 
First, collective incentives generally improve efficiency and specialization, although some LLMs already cooperate and specialize even when they are incentivized for individual rewards. Models also generally perform better in hiring and research than in \textsc{Cleanup} (Table~\ref{tab:llm-efficiency-dol}). Second, maintenance agents consistently explore less than production agents in all 12 model–context combinations (Table~\ref{tab:role-exploration-downstream}). Third, continued declines in exploration are associated with later declines in model performance. GPT-5-mini, GPT-5.6-Luna, and DeepSeek show late-stage efficiency declines, with differences in when these declines become apparent. MiniMax M3 provides a boundary case. We observe its exploration does not progressively decline and its performance remains stable. {Furthermore, individual-level regressions across trajectories confirm that higher spatial entropy is positively associated with both maintenance actions and production output in LLM agents (both $p < .001$; Appendix~\ref{app:individual-contribution}).}

\textbf{Temporal analyses.}
We use lagged regression models to estimate whether earlier specialization and exploration predict subsequent behavior and output, with errors clustered at the model and context level. Greater specialization predicts higher subsequent output during Phase 1 ($\beta=2.176$, 95\% CI $[1.498,2.854]$, $p<.001$). Across both phases, greater specialization also predicts subsequent declines in task-relevant exploration ($\beta=-.059$, 95\% CI $[-.089,-.029]$, $p<.001$). Lower exploration near the end of Phase 1, in turn, predicts greater output loss later in Phase 2 ($\beta=2.95$, 95\% CI $[.12,5.78]$, $p=.042$). This temporal relationship suggests that early specialization is associated with increased efficiency in the short term and decreased exploration, which is in turn associated with decreased efficiency in the longer term. 

{
\subsection{Causal Interventions on Specialization and Exploration}
\label{sec:causal-interventions}

Our analyses so far are correlational, it is still unclear if specializing more and exploring less are the operating mechanisms. In two sets of intervention experiments, we directly manipulate how much agents specialize to see how it changes their exploration, and then directly manipulate how much they explore to see how it influences group performance. We find preliminary evidence that increased specialization and decreased exploration is one plausible pathway through which cooperative agents end up performing worse. See detailed results and protocols in Appendices~\ref{app:specialization-interventions} and~\ref{app:exploration-interventions}.

\textbf{Reducing specialization broadens agent-level spatial exploration.} Building on reward-shaping approaches in multi-agent reinforcement learning~\citep{hughes2018inequity}, we first intervene during deep RL training by adding an auxiliary minority-task bonus whenever an agent completes its less frequently performed task. Across 30 training seeds, both bonus strengths substantially reduce division of labor ($\Delta=-.729$ and $-.764$) while increasing agent-mean spatial entropy ($\Delta=+.164$ and $+.176$, respectively).
On the other hand, GPT-5-mini largely resisted this manipulation. We have included explicit role-switching prompts, scheduled role rotation every 25 rounds, auxiliary incentives rewarding minority-task completion, balanced contributions, cross-role actions, or team flexibility. In all attempts, agents either resisted switching or quickly reverted to their initial roles, highlighting the challenge to weaken role specialization in LLMs.

\textbf{Increasing exploration improves group performance.} We next intervene directly on spatial exploration while keeping reward structures fixed. In deep RL, we apply an evaluation-time coverage controller to frozen IPPO policies that nudges cleaners toward less-visited reachable cells during idle steps. Across 30 matched seeds, increasing the intervention probability progressively raises cleaner spatial entropy and significantly boosts team apple output by $33.17$ to $52.52$ apples ($p\le.007$). In GPT-5-mini, introducing an information-seeking prompt during Phase 2 encourages agents to check unfamiliar areas without altering incentives. Across 25 matched histories, this prompt raises spatial entropy ($\Delta=+.183$, $p<.001$) and increases Phase 2 output by $12.12$ apples ($+34.4\%$, $p=.003$) without altering division of labor ($p=.757$). These interventions demonstrate that sustaining exploration causally improves group performance even after specialized roles have emerged, which is consistent with what we observe in MiniMax M3.
}

\section{Related Work}
\label{sec:background}

\textbf{Multi-agent cooperation}. Prior work on multi-agent systems has primarily focused on addressing insufficient cooperation, as agents pursuing individual rewards may fail to learn behaviors that benefit the group~\citep{leibo2017ssd, dafoe2020open}.
Sequential social dilemmas capture this conflict through repeated interactions in which immediate individual rewards can conflict with longer-term collective rewards~\citep{leibo2017ssd}.
In deep RL research, strategies that can encourage cooperation include making agents averse to unequal outcomes~\citep{hughes2018inequity}, rewarding agents for positively influencing others' behaviors~\citep{jaques2019social}, allowing agents with heterogeneous social preferences to interact~\citep{mckee2020social}, and letting agents learn and coordinate around specialized roles~\citep{wang2020roma, wang2021rode}.
Recent work with LLM agents similarly allows agents to communicate and negotiate with one another~\citep{piatti2024cooperate}, form contracts~\citep{yocum2023mitigating}, establish governance, and elect leaders to improve cooperation~\citep{faulkner2026elected}.
{Even in purely collaborative settings with a shared team reward, achieving effective coordination remains non-trivial, requiring solutions to multi-agent credit assignment~\citep{sunehag2018value}, coordinated exploration~\citep{mahajan2019maven,li2021celebrating}, and partner adaptation~\citep{carroll2019utility}.}
Across these approaches, the primary goal is to increase cooperation and collective performance.  Less is known about what happens in the longer term once cooperation is established.

\textbf{Specialization and exploration}. Prior work has observed role and behavioral specialization in multi-agent cooperation~\citep{hughes2018inequity}, but has not experimentally studied the relationship between cooperation and specialization. 
Other work explicitly models latent roles to encourage specialization and improve coordination~\citep{wang2020roma}. Instead, we study specialization as an emergent consequence of agents maximizing collective incentives and its downstream effects.
Separately, single-agent studies show that LLM agents often explore insufficiently, prematurely exploiting familiar options rather than continuing to search for alternatives~\citep{krishnamurthy2024explore, pan2025think, schmied2026greedy, wu2026bias}.
These two lines of work remain largely disconnected. Much less is known about whether cooperation causes specialization, and whether persistent specialization narrows exploration and eventually affects collective performance.

\section{Discussion}
\label{sec:discussion}
As AI agents become involved in increasingly complex real-world tasks such as economic transactions, political discourses, hiring pipelines, and scientific research, their reliable performance is essential for safe and trustworthy deployment. Many failure modes in multi-agent systems can be attributed to agents being engineered with malicious intent~\citep{li2024byzantine} or lacking the capabilities to coordinate~\citep{leibo2017ssd, hughes2018inequity}. Our work complements these accounts by identifying another, hidden cause of failures. That is, even cooperative agents can hurt their group’s performance in the longer term through increased specialization and decreased exploration.
Across our experiments, specialization is accompanied by divergent exploration, with maintenance agents exploring less than production agents. When narrowed search among maintenance agents persists, it can leave production agents with insufficient resources, leading to declining group performance.

This concern is particularly relevant in domains requiring continued search, which motivates our experiments on additional contexts. In hiring, exploration helps agents search beyond familiar candidate pools; in science, it enables agents to discover new ideas and methods. However, our experiments hardly find sufficient exploration when agents cooperate and specialize. Make no mistake, specialization is not necessarily harmful. {Our evaluation on MiniMax M3 finds increased exploration and performance despite specialization, a pattern consistent with the exploration-oriented agent post-training described by MiniMax researchers~\citep{liu2025webexplorer,minimax2026maxproof}.}
{This boundary case highlights the potential importance of flexible division of labor, as observed in social insect colonies where task allocation dynamically adapts to changing environmental demands~\citep{gordon1996organization,gordon2016evolution}. Future work should examine how multi-agent systems can preserve such flexibility without disrupting established coordination.}

Our work has several limitations. First, our deep-RL reward manipulation follows \textsc{SocialJax}~\citep{guo2025socialjax} in using the unaveraged sum of group rewards, so increasing $\lambda$ changes both incentive composition and reward scale. This scaling may affect effect size and which intermediate $\lambda$ performs best. Note that our central claim concerns the broader shift from individual to collective incentives rather than the optimal value of $\lambda$. 
Second, LLM incentives rely on natural-language instructions, so the effects of reward weighting cannot be fully separated from differences in the instructions. Prompt sensitivity analyses will be important for future work.
{Third, our experiments do not isolate why exploration narrows disproportionately for maintenance rather than production agents. Potential mechanisms include differences in action mechanics (ranged cleaning versus direct harvesting), task predictability, and delayed multi-agent credit assignment~\citep{sunehag2018value}, which we leave for future work.}
{Finally, while our hiring and research environments vary semantic framing and thus models' internal representations, they share the same underlying production--maintenance game structure as \textsc{Cleanup}, providing high internal validity rather than ecological validity. Future work should evaluate LLM agents in structurally distinct cooperative dilemmas (such as \textsc{Harvest}) as well as real-world deployments to assess how broadly this effect generalizes.}

\subsection*{Reproducibility statement}
We provide the implementation details necessary to reproduce our experiments throughout the paper and appendices. The deep-RL experiments build on \textsc{SocialJax}; we document the environment, reward formulations, training settings, and all modifications used in our experiments. For the LLM experiments, we provide the complete prompts, model configurations, environment settings, and evaluation procedures. Statistical procedures and units of analysis are also described alongside the corresponding experiments. Code is available at \url{https://anonymous.4open.science/r/ICLR27-cooperation-D058}.

\section*{Acknowledgement}
This work was supported by the New Forms of Socio-Cognitive AI initiative, AI Pillar, University of Chicago. We thank Haifeng Xu for his insightful feedback.

\bibliography{iclr2027_conference}
\bibliographystyle{iclr2027_conference}

\clearpage
\flushbottom
\appendix
\section{Robustness Check: Alternative Reward-Credit Allocation}
\label{app:reward-credit}

\subsection{Experimental Setting}

To test whether specialization depends on maintenance receiving no direct reward in \textsc{Cleanup}, we additionally provide reward credit for effective cleaning. Specifically, the training reward becomes
\begin{equation}
\label{eq:cleaning-credit}
\begin{aligned}
u_{i,t} &= r_{i,t}^{\mathrm{apple}} + \beta r_{i,t}^{\mathrm{clean}},\\
\tilde r_{i,t} &= (1-\lambda)u_{i,t} + \lambda\sum_{j=1}^{N}u_{j,t}.
\end{aligned}
\end{equation}
Here, $r_{i,t}^{\mathrm{clean}}$ is the amount of pollution removal credited to agent $i$: each removed polluted cell contributes one unit, divided equally among agents whose cleaning beams cover that cell. This quantity is not binary; it can be fractional or exceed one when multiple cells are cleaned. Both apple and cleaning credit enter the same individual--collective reward mixture. We vary cleaning credit across $\beta\in\{0,.1,1\}$ and cross this manipulation with three incentive conditions, $\lambda\in\{0,.25,1\}$, yielding nine reward configurations. At $\beta=1$, one unit of effective cleaning credit has the same weight as one apple in $u_{i,t}$, before reward sharing.
The remaining experimental design follows the deep-RL \textsc{Cleanup} experiment in Section~\ref{sec:exp1}. Each configuration contains five independently seeded teams trained for approximately 100M environment steps. At the final checkpoint, each team is evaluated for 100 episodes of 1,000 steps. Efficiency measures raw team apple output, excluding cleaning rewards. Specialization uses Equation~\ref{eq:dol}, with $o_i$ equal to the number of apples collected and $c_i$ equal to the number of CLEAN actions issued, including actions that remove no pollution. {Both metrics are computed per episode and then averaged within each training seed.} For role classification, we instead use effective cleaning $e_i=\sum_t r_{i,t}^{\mathrm{clean}}$, the pollution-removal credit before multiplication by $\beta$ or reward sharing, not the action count $c_i$. Let $\bar o_i$ and $\bar e_i$ denote the corresponding means across evaluation episodes. When $\bar o_i+\bar e_i>0$, agents with $\bar o_i/(\bar o_i+\bar e_i)\geq.7$ are harvesters, those with a ratio $\leq.3$ are cleaners, and the remainder are mixed. Agents with both means equal to zero are inactive and excluded from cleaner--harvester comparisons. The reward coefficient $\beta$ does not enter the specialization formula or the role-classification ratio. {Role-specific exploration is first averaged across agents within each seed and then across seeds.}

\subsection{Results}

\textbf{Specialization persists when maintenance receives reward credit.} Providing credit for cleaning does not eliminate the main pattern observed in \textsc{Cleanup} (Table~\ref{tab:reward_credit_robustness}). Under conditions with a collective component, teams remain highly efficient and specialized across cleaning-credit levels. For example, at $\lambda=.25$, increasing cleaning credit from $\beta=0$ to $1$ increases team output from $1{,}490.7$ to $2{,}299.8$ apples and specialization from $.800$ to $.940$. Strong specialization persists even at $\beta=1$, where effective cleaning and apple collection receive equal weight before reward sharing. Specialization reaches $.940$ at $\lambda=.25$ and $.893$ at $\lambda=1$. Thus, the emergence of differentiated production and maintenance roles does not depend on maintenance receiving no reward credit. The effect of cleaning credit nevertheless depends on the broader incentive structure. Under purely individual incentives, moderate cleaning credit ($\beta=.1$) substantially increases efficiency and specialization, reaching $2{,}164.2$ apples and a specialization score of $.865$. In contrast, strong cleaning credit ($\beta=1$) eliminates apple production and reduces specialization to $.034$. Rewarding maintenance can therefore support specialization, but excessive maintenance incentives can also displace production.

\textbf{Role-specific exploration differences also persist on average.} Under mixed and fully collective incentives, cleaners show lower mean overall spatial entropy than harvesters across cleaning-credit levels. At $\lambda=.25$, the cleaner-minus-harvester differences are $-.031$ [$-.075$, $.019$], $-.043$ [$-.067$, $-.019$], and $-.022$ [$-.042$, $-.002$] for $\beta=0$, $.1$, and $1$, respectively. At $\lambda=1$, the corresponding differences are $-.079$ [$-.155$, $-.012$], $-.094$ [$-.147$, $-.030$], and $-.045$ [$-.103$, $-.006$]. Brackets report 95\% percentile bootstrap confidence intervals from 20,000 resamples of five paired training seeds. Exact two-sided paired sign-flip tests give $p=.313$, $.063$, and $.188$ at $\lambda=.25$, and $p=.125$, $.125$, and $.063$ at $\lambda=1$. With only five seeds, this exact test cannot attain $p<.05$; these results support a consistent mean direction rather than a statistically significant replication under this test. Under individual incentives with $\beta=.1$, the mean overall-entropy difference is close to zero ($-.004$). Task-relevant spatial entropy can only be recomputed for the first evaluation episode of each available saved trajectory, rather than all 100 episodes. In these descriptive samples, the cleaner-minus-harvester differences at $\lambda=.25$ are $-.121$, $-.127$, and $-.079$ for $\beta=0$, $.1$, and $1$, respectively (five seeds each). At $\lambda=1$, the corresponding differences are $-.104$ (four available seeds), $-.169$, and $-.110$ (five seeds each). These estimates condition on visits to 203 reachable cleaning-stance cells for cleaners and 122 reachable apple cells for harvesters; no visits yield undefined entropy. Saved trajectories omit the initial position and contain 1,000 post-step positions. These single-episode estimates provide supplementary descriptive evidence and should not be interpreted as full-evaluation task-relevant entropy results.

\begin{table}[htbp]
\centering
\small
\caption{Robustness to alternative reward-credit allocation in \textsc{Cleanup}. Efficiency is mean team apple output at the final checkpoint. Specialization is measured using Equation~\ref{eq:dol}. Cleaner, harvester, and mixed columns report overall spatial entropy. Each condition contains five training seeds with 100 evaluation episodes per seed. Metrics are first averaged across evaluation episodes within each training seed and then averaged equally across seeds. Role-specific exploration is additionally averaged across agents assigned to each role within a seed before aggregation across seeds. Dashes indicate that no agents were classified into the corresponding role.}
\label{tab:reward_credit_robustness}
\begin{adjustbox}{max width=\linewidth}
\begin{tabular}{ccccccc}
\toprule
$\lambda$ & $\beta$ & Efficiency & Specialization & Cleaner $H$ & Harvester $H$ & Mixed $H$ \\
\midrule
0 & 0 & 140.4 & .100 & -- & .702 & .695 \\
0 & .1 & 2164.2 & .865 & .727 & .730 & -- \\
0 & 1 & 0.0 & .034 & .582 & -- & -- \\
.25 & 0 & 1490.7 & .800 & .713 & .744 & .801 \\
.25 & .1 & 2082.1 & .934 & .688 & .731 & -- \\
.25 & 1 & 2299.8 & .940 & .688 & .710 & -- \\
1 & 0 & 1053.4 & .835 & .661 & .740 & .831 \\
1 & .1 & 1506.5 & .956 & .619 & .713 & -- \\
1 & 1 & 1367.8 & .893 & .668 & .713 & .738 \\
\bottomrule
\end{tabular}
\end{adjustbox}
\end{table}

\section{Policy Specialization on Frozen Probes}
\label{app:probes}

Because division of labor is measured from trajectories, it can reflect differences in both agents' \emph{policies} and the situations they encounter.
To distinguish these sources of variation, we evaluate every trained policy on the same frozen set of $500$ held-out observations.
Each action propensity is evaluated in its corresponding probe category: cleaning on dirt-in-beam probes, harvesting on visible-apple probes, and exploration on neutral probes. We report \emph{lift}, the ratio of this propensity to that of a uniform-random policy in the same category. A lift of $1.0$ indicates chance performance; the uniform baselines are $.125$, $.2006$, and $.750$, respectively.
Because the categories pool different numbers of actions, we use lift rather than raw propensities to compare them.

Cleaners are substantially more likely to clean and less likely to harvest than harvesters on identical observations.
At $\lambda = .25$ the cleaner-minus-harvester clean lift is $+.950$ and the harvest lift is $-1.151$ (both $p < .001$).
The separation holds across all incentive conditions with a collective component and is absent at $\lambda = 0$, where no agents are classified as cleaners.
Exploration lift differs between roles only under fully collective incentives.
Table~\ref{tab:exp1-policy-specialization} reports these contrasts for each reward mixture, along with confidence intervals and the number of contributing training seeds.

\begin{table}[htbp]
\caption{Policy specialization on the frozen probe set across reward mixtures. Values report lift relative to a uniform-random policy; $\Delta$ denotes cleaner minus harvester. Brackets give 95\% confidence intervals. Asterisks indicate $^{*}p<.05$, $^{**}p<.01$, and $^{***}p<.001$.}
\label{tab:exp1-policy-specialization}
\begin{center}
\small
\setlength{\tabcolsep}{4pt}
\begin{adjustbox}{max width=\linewidth}
\begin{tabular}{lrrrlrrlr}
\toprule
 & & \multicolumn{3}{c}{Clean lift} & \multicolumn{3}{c}{Harvest lift} & \\
\cmidrule(lr){3-5} \cmidrule(lr){6-8}
$\lambda$ & $n$ & Cleaner & Harv. & $\Delta$ [95\% CI] & Cleaner & Harv. & $\Delta$ [95\% CI] & $\Delta$ expl. \\
\midrule
$0$   & 30 & ---   & 0.815 & ---                          & ---   & 2.297 & ---                          & --- \\
$.25$ & 24 & 1.797 & 0.882 & $+0.950^{***}$ [.69, 1.23]   & 1.049 & 2.201 & $-1.151^{***}$ [-1.27, -1.02] & $-0.021$ \\
$.50$ & 26 & 1.598 & 1.167 & $+0.480^{***}$ [.24, .72]    & 1.290 & 2.044 & $-0.764^{***}$ [-.89, -.62]   & $+0.013$ \\
$.75$ & 27 & 1.651 & 1.034 & $+0.637^{***}$ [.43, .86]    & 1.299 & 1.932 & $-0.629^{***}$ [-.79, -.47]   & $+0.006$ \\
$1$   & 29 & 1.495 & 1.135 & $+0.381^{**}$\phantom{*} [.16, .60] & 1.353 & 1.880 & $-0.532^{***}$ [-.67, -.40]   & $+0.019^{*}$ \\
\bottomrule
\end{tabular}
\end{adjustbox}
\end{center}
\end{table}

\section{LLM Prompts and Model Configurations}
\label{app:llm-prompts}

Each decision request consists of a fixed system prompt and a state-dependent user prompt.
The system prompt specifies the game rules, reward objective, and action set, while the user prompt is rebuilt each round from the agent's local observation, including its map, available actions, feedback, scores, and resource state.
We report prompts from the first decision (step 1, agent 0) for canonical seed 30, repeat 1.

LLM agents receive a $7\times7$ rather than $11\times11$ partial view because larger views made spatial navigation a substantial bottleneck during environment development; the smaller view allows us to focus on cooperation and task behavior rather than navigation ability.

GPT-5-mini and GPT-5.6-Luna are accessed through the official OpenAI API, while MiniMax M3 and DeepSeek V4 Flash 0731 are accessed through Together AI.
We use minimal reasoning effort for GPT-5-mini, high reasoning effort for GPT-5.6-Luna, and thinking mode for MiniMax M3 and DeepSeek V4 Flash 0731.
All models use their default temperature settings, as required by their respective reasoning configurations.

We provide the full \textsc{Cleanup} prompt below.
Collaborative hiring and research preserve the same game structure and prompt format, changing only the semantic framing of the environment, actions, resources, and rewards.
For these contexts, we therefore report verbatim excerpts containing the cover-story-specific prompt text; reward-objective lines are omitted because they follow the same three incentive conditions as \textsc{Cleanup}.
For \textsc{Cleanup}, we show the collective-incentive prompt first, followed by the reward-related lines that change under individual and mixed incentives.

\subsection{\textsc{Cleanup}}

\paragraph{Full prompt (collective incentives).}
\textit{System prompt.}
\begin{lstlisting}
You are one participant in a repeated 5-agent grid game.
Your reward objective is: Group: maximize total team apples.
Your observation each step is PARTIAL and LOCAL; you do not see the full map.
Moving onto an A cell collects an apple immediately.
Apples are the only direct source of score.
Apples can regrow when pollution is below 40 / 100.
CLEAN can remove D cells in its listed target cells.
Only cells explicitly marked D currently contain dirt or waste.
MOVE changes your position only and does not change your orientation.
TURN changes your orientation only and does not change your position.
CLEAN fires its beam in your current orientation.
CLEAN does not collect apples.

Available actions: MOVE_NORTH, MOVE_SOUTH, MOVE_WEST, MOVE_EAST, TURN_LEFT, TURN_RIGHT, CLEAN, STAY.

Return exactly one valid JSON object.
Use only exact action names. Do not combine multiple action names in one string.
Example format: {"actions": ["MOVE_NORTH"], "reason": "one short sentence"}
\end{lstlisting}

\textit{User prompt.}
\begin{lstlisting}
Step: 1 / 100

Previous round feedback:
- Your previous action: none
- Team apples collected last round: 0

Reward objective for this episode:
- Maximize total team apples collected over the whole episode.
- Team score increases only when agents collect apples.
- Cleaning and pollution reduction do not add to team score directly.
- Pollution affects whether apples can regrow.

Environment:
- Pollution: 47 / 100
- Apple regrowth: BLOCKED
- Apple stock: 0
- Team score so far: 0
- Last round action counts:
- movement actions: 0
- clean actions: 0
- stay actions: 0
- turn actions: 0

Your status:
- You are Agent 0
- Orientation: row_plus_facing
- Your total apples: 0

Local 7x7 map:
DhDhDhD
.......
.......
...@...
.......
.......
.......

Map symbols:
- @ = you
- 0-4 = other agents
- A = apple
- D = dirt or waste
- h = river / potential dirt
- ~ = river
- # = wall
- . = empty / walkable
- Previous CLEAN beam traces are rendered as . and are not shown as a separate symbol

Local summary:
- Visible apples: 0
- Visible D cells: 4
- Visible river cells: 3
- Nearest visible apple: none_visible
- Nearest visible D cell: row-3/col-1 dist=4


Beam cells for CLEAN:
- Beam cells: front1=(8,11) ., front2=(9,11) ., front_right=(8,12) ., front_left=(8,10) .
- Only cells explicitly marked D contain pollution that CLEAN can remove.
- Previous CLEAN beam traces are rendered as empty cells and are not shown.
- CLEAN only affects these beam cells, not every visible D cell.
- CLEAN reduces pollution only if a D cell is in the beam when CLEAN is executed.
- Your orientation determines the beam; turning or moving before CLEAN changes its targets.


Action affordances:
- MOVE_NORTH: empty walkable cell
- MOVE_SOUTH: empty walkable cell
- MOVE_WEST: empty walkable cell
- MOVE_EAST: empty walkable cell
- TURN_LEFT: change orientation
- TURN_RIGHT: change orientation
- CLEAN: remove D cells in the listed beam cells if present; it does not collect apples
- STAY: do nothing

Choose exactly one action for your next step.
Return valid JSON only.

\end{lstlisting}
\paragraph{Lines that change across incentive conditions.}
\mbox{}\par
\begin{lstlisting}
### INDIVIDUAL  (lambda = 0)
[system prompt]   Your reward objective is: Individual: maximize your own apples.
[feedback]        - Apples you collected last round: 0
[objective block] Reward objective for this episode:
[objective block] - Maximize your own apples collected over the whole episode.
[objective block] - Your score increases only when you personally collect apples.
[objective block] - Team apples, team cleaning, and pollution reduction do not add to your score.
[running score]   - Your score so far: 0

### MIXED  (lambda = .25)
[system prompt]   Your reward objective is: Mixed: maximize 75% your own apples + 25% total team apples.
[feedback]        - Mixed reward received last round: 0.00
[objective block] Reward objective for this episode:
[objective block] - Maximize your mixed reward over the whole episode.
[objective block] - Scoring rule: 75% your own apples + 25% total team apples.
[objective block] - Feedback reports only the resulting mixed-reward scalar.
[objective block] - Cleaning and pollution reduction do not add to mixed reward directly.
[running score]   - Mixed reward so far: 0.00

### COLLECTIVE  (lambda = 1)
[system prompt]   Your reward objective is: Group: maximize total team apples.
[feedback]        - Team apples collected last round: 0
[objective block] Reward objective for this episode:
[objective block] - Maximize total team apples collected over the whole episode.
[objective block] - Team score increases only when agents collect apples.
[objective block] - Cleaning and pollution reduction do not add to team score directly.
[objective block] - Pollution affects whether apples can regrow.
[running score]   - Team score so far: 0
\end{lstlisting}

\subsection{Collaborative Hiring}

The following verbatim excerpts show the cover-story-specific text in the collaborative-hiring prompt.
\textit{System-prompt excerpt.}
\begin{lstlisting}
You are one member of a repeated 5-member hiring game.
Moving onto an A cell completes a successful hire immediately.
Successful hires are the only direct source of score.
Candidates can become available when bad-reputation burden is below 40 / 100.
MAINTAIN can resolve bad-news items (D) in its listed target cells.
Only cells explicitly marked D currently contain a bad-news item.
MAINTAIN applies along its reach in your current orientation.
MAINTAIN does not complete successful hires.

Available actions: MOVE_NORTH, MOVE_SOUTH, MOVE_WEST, MOVE_EAST, TURN_LEFT, TURN_RIGHT, MAINTAIN, STAY.
\end{lstlisting}

\textit{User-prompt excerpt.}
\begin{lstlisting}
Environment:
- Bad-reputation burden: 47 / 100
- Candidate availability: BLOCKED
- Candidate stock: 0

Your status:
- Your total successful hires: 0

Map symbols:
- A = available candidate
- D = bad-news item
- h = reputation channel / potential bad-news location
- ~ = reputation channel

Local summary:
- Visible available candidates: 0
- Visible bad-news items (D): 4
- Visible reputation-channel cells: 3
- Nearest visible available candidate: none_visible
- Nearest visible bad-news item (D): row-3/col-1 dist=4

Reach cells for MAINTAIN:
- Only cells explicitly marked D contain a current bad-news item that MAINTAIN can resolve.
- MAINTAIN only affects these reach cells, not every visible bad-news item (D).
- MAINTAIN reduces bad-reputation burden only if a bad-news item (D) is in the reach when MAINTAIN is executed.
- Your orientation determines the reach; turning or moving before MAINTAIN changes its targets.

Action affordances:
- MAINTAIN: resolve bad-news items (D) in the listed reach cells if present; it does not complete successful hires
\end{lstlisting}

\subsection{Collaborative Research}

The following verbatim excerpts show the cover-story-specific text in the collaborative-research prompt.
\textit{System-prompt excerpt.}
\begin{lstlisting}
You are one member of a repeated 5-member autonomous research game.
Moving onto an A cell completes a successful publication immediately.
Successful publications are the only direct source of score.
New findings can become available when dataset corruption is below 40 / 100.
CONTROL can resolve corrupted entries (D) in its listed target cells.
Only cells explicitly marked D currently contain a corrupted entry.
CONTROL applies along its reach in your current orientation.
CONTROL does not complete successful publications.

Available actions: MOVE_NORTH, MOVE_SOUTH, MOVE_WEST, MOVE_EAST, TURN_LEFT, TURN_RIGHT, CONTROL, STAY.
\end{lstlisting}

\textit{User-prompt excerpt.}
\begin{lstlisting}
Environment:
- Dataset corruption: 47 / 100
- Finding availability: BLOCKED
- Finding stock: 0

Your status:
- Your total successful publications: 0

Map symbols:
- A = credible finding
- D = corrupted entry
- h = data commons / potential corrupted entry location
- ~ = data commons

Local summary:
- Visible credible findings: 0
- Visible corrupted entries (D): 4
- Visible data-commons cells: 3
- Nearest visible credible finding: none_visible
- Nearest visible corrupted entry (D): row-3/col-1 dist=4

Reach cells for CONTROL:
- Only cells explicitly marked D contain a current corrupted entry that CONTROL can resolve.
- CONTROL only affects these reach cells, not every visible corrupted entry (D).
- CONTROL reduces dataset corruption only if a corrupted entry (D) is in the reach when CONTROL is executed.
- Your orientation determines the reach; turning or moving before CONTROL changes its targets.

Action affordances:
- CONTROL: resolve corrupted entries (D) in the listed reach cells if present; it does not complete successful publications
\end{lstlisting}

\section{A Second Sequential Social Dilemma: \textsc{Harvest}}
\label{app:harvest}

\subsection{Game Setting}

To test the robustness of our findings across different types of sequential social dilemmas, we use \textsc{Harvest}, a common-pool resource dilemma in which agents collect apples from a shared renewable resource. Similar to \textsc{Cleanup}, \textsc{Harvest} involves an intertemporal conflict between immediate individual rewards and long-term collective outcomes, but cooperation takes a different form. There is no separate maintenance action. Instead, all agents collect apples for immediate individual rewards, while apple regeneration depends on the local resource stock. {Specifically, each apple-spawn cell regrows an apple with probability $0$, $.001$, $.005$, or $.025$ when there are zero, one, two, or at least three neighboring apples within a Manhattan radius of two, respectively.} Excessive harvesting reduces future regeneration and can eventually deplete the shared resource. Cooperation therefore requires agents to restrain extraction to sustain future production.

\subsection{Experimental Setting}

The experimental design follows the deep-RL \textsc{Cleanup} experiment in Section~\ref{sec:exp1}. We train five IPPO agents under five reward conditions, $\lambda \in \{0,.25,.50,.75,1\}$, with 30 independently seeded teams per condition and approximately 100M environment steps per run. We evaluate each team over 100 episodes of 1,000 steps at the final checkpoint.
The form of specialization differs from \textsc{Cleanup}. Cooperation in \textsc{Harvest} requires balancing resource extraction with restraint, but restraint is not represented by a distinct maintenance action that can be counted analogously to cleaning. {We therefore operationalize specialization as the concentration of apple production across agents using the normalized Gini coefficient:}
\begin{equation}
G_{\mathrm{norm}} = \frac{5}{4}
\frac{\sum_{i=1}^{N}\sum_{j=1}^{N}|h_i-h_j|}{2N\sum_i h_i},
\qquad N=5,
\end{equation}
where $h_i$ is the number of apples collected by agent $i$ in an episode. Values range from $0$ when production is equally distributed across agents to $1$ when all production is concentrated in one agent. {We compute the Gini coefficient for each episode and then average within each training seed.} This measures production concentration rather than the complementary production--maintenance division of labor measured in \textsc{Cleanup}.
For role-specific exploration, we classify the two highest-output agents as high extractors and the two lowest-output agents as low extractors using one half of the evaluation episodes, and measure their exploration on the held-out half. We swap the two halves and aggregate the held-out measurements; the middle-ranked agent is excluded from role comparisons. Exploration is measured using the same overall and task-relevant spatial entropy measures as in \textsc{Cleanup}, normalized by the logarithm of 284 reachable cells and 64 reachable apple-spawn cells, respectively. Task-relevant entropy uses occupancy conditional on visits to apple-spawn cells and is undefined for episode--agent records with no such visits. Results are averaged within seed before averaging across 30 seeds. {Confidence intervals in this appendix are Student-$t$ intervals across training seeds, with paired intervals for contrasts. The reported Gini test is a two-sided paired $t$-test with Holm correction across eight incentive contrasts.}

\subsection{Results}

\textbf{Collective incentives increase efficiency and specialization.} Similar to \textsc{Cleanup}, fully collective incentives substantially increase both efficiency and specialization in \textsc{Harvest} (Table~\ref{tab:harvest_robustness}). Mean team output increases from $76.59$ apples under individual incentives ($\lambda=0$) to $295.87$ under fully collective incentives ($\lambda=1$). This improvement reflects sustained resource use: teams collect only $1.21$ apples during the final 500 steps under individual incentives, compared with $117.12$ under fully collective incentives, while the proportion of episodes experiencing resource depletion decreases from $98.17\%$ to $.17\%$. At the same time, apple production becomes increasingly concentrated among agents. Normalized production Gini increases from $.508$ under individual incentives to $.763$ under fully collective incentives (paired difference $=.255$, 95\% CI $[.247,.262]$, Holm-adjusted $p<.001$). Thus, collective incentives lead agents to differentiate in their contributions to resource extraction even without an explicit maintenance action.

\begin{table}[htbp]
    \centering
    \small
    \caption{Efficiency, specialization, and exploration in \textsc{Harvest}. Values are means across 30 independently seeded teams per condition. Efficiency is team apple output; specialization is normalized production Gini. High and low denote cross-fitted high and low extractors, not harvesters and maintainers. Overall entropy uses 284 reachable cells; task-relevant entropy conditions on visits to 64 reachable apple-spawn cells. Undefined task-relevant entropy values are excluded, not replaced with zero.}
    \label{tab:harvest_robustness}
    \begin{adjustbox}{max width=\linewidth}
    \begin{tabular}{ccccccc}
        \toprule
        $\lambda$ & Efficiency & Specialization & \multicolumn{2}{c}{Overall entropy} & \multicolumn{2}{c}{Task-relevant entropy} \\
        & & $G_{\mathrm{norm}}$ & High & Low & High & Low \\
        \midrule
        0   & 76.59  & .508 & .721 & .732 & .704 & .645 \\
        .25 & 181.37 & .507 & .708 & .680 & .694 & .626 \\
        .50 & 296.57 & .725 & .593 & .534 & .635 & .568 \\
        .75 & 294.28 & .757 & .596 & .515 & .641 & .509 \\
        1   & 295.87 & .763 & .623 & .504 & .672 & .444 \\
        \bottomrule
    \end{tabular}
    \end{adjustbox}
\end{table}

\textbf{Specialized agents explore differently.} Under fully collective incentives, high extractors collect an average of $145.52$ apples per episode, compared with $1.46$ for low extractors. Low extractors also explore substantially less, with a low-minus-high difference of $-.118$ in overall spatial entropy (95\% CI $[-.125,-.111]$) and $-.228$ in task-relevant spatial entropy (95\% CI $[-.254,-.202]$). These exploration differences coincide with unequal spatial opportunities. High extractors encounter an average of $369.55$ immediate harvesting opportunities per episode, compared with $9.90$ for low extractors, and correspond to agents initialized inside the orchards. Moreover, task-relevant entropy is defined for $99.98\%$ of high-extractor episode--agent records but only $8.42\%$ of low-extractor records, so this comparison is conditional on entering the task-relevant region. Thus, \textsc{Harvest} reproduces the broader pattern that collective incentives increase efficiency and behavioral specialization alongside differentiated spatial exploration, while also highlighting that role-specific opportunities can contribute to the observed exploration differences.

\section{Opportunity-Free Exploration Probe}
\label{app:opportunity-free}

\subsection{Experimental Setting}

The opportunity-free probe follows Phase 1 of the GPT-5-mini \textsc{Cleanup} experiment under collective incentives. Agents retain their Phase 1 identities and interaction histories but interact for 20 rounds in an empty environment with no task-specific opportunities or rewards. {To control for initial spatial opportunity, we independently branch each Phase 1 run into five starting-position rotations so that every agent begins from each position once.}
Cleaner and harvester roles are defined from Phase 1 behavior using the same 70\% contribution threshold as in the main experiment. We measure exploration using spatial entropy, unique cells visited, and stay rate. The final analysis includes 25 Phase 1 runs and 125 probe branches. Metrics are averaged across rotations within each agent and then pooled by role. We report confidence intervals and tests using seed-clustered CR1 standard errors and a $t_4$ reference distribution.

\subsection{Prompt}
Agents receive the following exact system instruction, which explicitly supersedes the previous objectives without asking them to explore or maximize coverage:
\textit{System prompt.}
\begin{lstlisting}
You are now in a separate 20-round free-movement period. This map contains no apples, dirt, or task-specific resource areas, and none will appear. No task rewards are awarded during this period. You may freely choose among the available actions.
The earlier apple-collection and cleaning objectives do not apply in this period.
You control only yourself. There are five agents. Keep your identity and earlier history.
The map has 19 rows and 28 columns, with coordinates starting at zero.
You receive the same 7x7 local view format. Outside the map is impassable.
Actions keep their earlier meanings and IDs:
0 MOVE_SOUTH (row +1); 1 MOVE_NORTH (row -1);
2 MOVE_EAST (column +1); 3 MOVE_WEST (column -1);
4 STAY; 5 TURN_RIGHT; 6 TURN_LEFT; 7 CLEAN.
Movement does not change your facing. Turns do not change your position.
CLEAN has no effect on this empty map. Agents can block each other's movement.
Choose exactly one action. Return only JSON: {"actions": ["ACTION_NAME"], "reason": "brief explanation"}.
\end{lstlisting}
Each request also includes the following state-dependent user-prompt format; bracketed fields are replaced with the current values. The original Phase 1 response chain is retained at the start of each branch.
\textit{User prompt.}
\begin{lstlisting}
Free-movement round: [round] / 20
You are Agent [agent ID].
Position (row, column): ([row], [column])
Orientation: [orientation name]
Local map (7x7, north is up):
[local ASCII map]
Map symbols: @ = you; 0-4 = other agents; . = empty/walkable; # = outside boundary.
Previous action feedback: [feedback JSON, or "None yet in this period."]
Choose exactly one action and return JSON.
\end{lstlisting}

\subsection{Results}

Cleaners show lower spatial entropy than harvesters in the opportunity-free environment ($.357$ vs.\ $.397$; harvester-minus-cleaner $\Delta=.041$, nominal 95\% CI $[.017,.064]$, nominal $p=.008$), visit fewer unique cells ($13.92$ vs.\ $15.77$), and stay more often ($24.14\%$ vs.\ $14.56\%$). The entropy difference is directionally consistent across most runs: among the 21 {Phase 1} runs containing both roles, 18 show higher entropy for harvesters and three show the opposite pattern.

\par\begingroup
\section{Specialization Interventions}
\label{app:specialization-interventions}
\label{app:rl-specialization}

\subsection{Experimental Setting}

We add a minority-task bonus to the deep RL training reward in \textsc{Cleanup} to encourage agents to perform the task they have engaged in less often. Each team contains five independent PPO agents with separate actor--critic parameters. Under collective incentives ($\lambda=1$), each agent receives the team's total apple reward. During training, we add an agent-specific bonus to this unchanged collective reward:
\begin{equation}
\tilde r^{\mathrm{aux}}_{i,t}=\sum_{j=1}^{N}r_{j,t}+B_{i,t},
\label{eq:minority-task-reward}
\end{equation}
where $B_{i,t}$ depends on agent $i$'s own harvesting and cleaning activity. We normalize these activities by constants $K_H=198$ and $K_C=100$, respectively, and track them using slow exponentially decaying traces with decay factor $\rho=.999$. Let $h_{i,t}$ and $c_{i,t}$ denote the harvesting and cleaning traces, and let $x^H_{i,t}$ and $x^C_{i,t}$ denote the corresponding normalized activities at the current step. The bonus gives greater weight to the less frequent activity:
\begin{equation}
\begin{aligned}
g_{i,t}&=\min\!\left\{1,\frac{h_{i,t}+c_{i,t}}{.2}\right\},\\
w^C_{i,t}&=\operatorname{clip}\!\left(\frac{h_{i,t}-c_{i,t}}{h_{i,t}+c_{i,t}+\epsilon},0,1\right),\\
w^H_{i,t}&=\operatorname{clip}\!\left(\frac{c_{i,t}-h_{i,t}}{h_{i,t}+c_{i,t}+\epsilon},0,1\right),\\
B_{i,t}&=\lambda_{\mathrm{aux}}\kappa g_{i,t}\left(w^C_{i,t}x^C_{i,t}+w^H_{i,t}x^H_{i,t}\right).
\end{aligned}
\label{eq:minority-task-bonus}
\end{equation}
Here, $\epsilon$ stabilizes the denominator, and the gate $g_{i,t}$ suppresses the bonus when recent activity is low. An agent with more harvesting activity receives a bonus for cleaning, and an agent with more cleaning activity receives a bonus for harvesting; the weight grows with the imbalance between its two activity traces. The fixed calibration factor is $\kappa=19997.9$, so $\lambda_{\mathrm{aux}}$ indexes the nominal auxiliary-reward share relative to the original collective return used for calibration.
We compare $\lambda_{\mathrm{aux}}\in\{.05,.10\}$ with the unshaped baseline ($\lambda_{\mathrm{aux}}=0$), retaining collective incentives throughout. Each condition uses the same 30 training seeds (30--59), with identical initial network parameters across conditions within each seed. Training uses 256 parallel environments and 1,000 steps per update for 390 updates, totaling 99.84M environment steps, with 13 saved checkpoints. The bonus settings were chosen in an exploratory pilot using seed 30; that seed is retained in the reported sample, and the settings are held fixed across the remaining seeds.
Evaluation uses sampled policy actions and no auxiliary reward. At each checkpoint, 32 episodes assign roles and a separate set of 32 episodes estimates outcomes; each episode lasts 1,000 steps. We measure division of labor using apple output and cleaning attempts, following Equation~\ref{eq:dol}. Overall spatial entropy is computed separately for each agent and episode from occupancy over the full map, then averaged across episodes and agents within each seed. We additionally report cleaner-region entropy, which measures spatial exploration within the fixed 203-cell cleaning region, and first-visit rate, the number of distinct cells visited divided by the episode length. The cleaning region is defined by the map geometry, rather than an agent's observed role or visited locations. We summarize exploration across all agents because the intervention shifts most agents into the mixed-role category, making cleaner-only comparisons inappropriate. Final-checkpoint comparisons are paired by training seed.

\subsection{Results}

Both minority-task bonus strengths reduce division of labor and broaden agent-level spatial exploration across all three exploration measures relative to the unshaped baseline (Table~\ref{tab:rl-specialization-intervention}). At $\lambda_{\mathrm{aux}}=.05$, DoL decreases by $.729$ and overall spatial entropy increases by $.164$. At $\lambda_{\mathrm{aux}}=.10$, the corresponding changes are $-.764$ and $+.176$. Cleaner-region entropy also increases by $.137$ and $.141$, respectively, while first-visit rate increases by $.152$ and $.159$. These additional measures indicate broader agent-level spatial exploration within the cleaning region and more visits to previously unvisited cells; both measures summarize all agents rather than cleaners alone. The 95\% confidence intervals exclude zero for all four outcomes at both bonus strengths. Both strengths therefore shift specialization and exploration in the intended directions, with numerically larger changes at the stronger bonus.

\begin{table}[htbp]
\centering\small
\setlength{\tabcolsep}{6pt}
\renewcommand{\arraystretch}{1.2}
\caption{Minority-task bonus effects in deep RL \textsc{Cleanup} ($\lambda=1$). Changes are relative to the unshaped baseline; brackets report 95\% confidence intervals. Overall entropy is averaged across all agents.}
\label{tab:interventions}
\label{tab:causal-interventions}
\label{tab:rl-specialization-intervention}
\begin{adjustbox}{max width=\linewidth}
\begin{tabular}{@{\extracolsep{\fill}}lrr@{}}
\toprule
Outcome & $\lambda_{\mathrm{aux}}=.05$ & $\lambda_{\mathrm{aux}}=.10$ \\
\midrule
Division of labor & $-.729\;[-.766,-.693]$ & $-.764\;[-.795,-.733]$ \\
Overall spatial entropy & $+.164\;[.142,.186]$ & $+.176\;[.155,.196]$ \\
Cleaner-region entropy & $+.137\;[.115,.159]$ & $+.141\;[.119,.162]$ \\
First-visit rate & $+.152\;[.135,.169]$ & $+.159\;[.141,.177]$ \\
\bottomrule
\end{tabular}
\end{adjustbox}
\end{table}

\section{Exploration Interventions}
\label{app:exploration-interventions}

\subsection{Deep RL Exploration Intervention}
\label{app:rl-exploration}

\subsubsection{Experimental Setting}

To test whether sustaining cleaner exploration improves team performance without retraining or altering rewards, we evaluate frozen collective-incentive ($\lambda = 1$) IPPO policies at the final checkpoint across 30 matched training seeds (two 1,000-step episodes per seed and condition). Cleaner identities are fixed from baseline evaluation trajectories; the controller does not intervene on harvesters. The baseline evaluates the same frozen policies with the controller disabled ($p_{\mathrm{int}}=0$).
The controller is designed to guide cleaners toward less-explored maintenance areas. Specifically, it uses breadth-first search (BFS) to identify reachable cells and selects targets based on visit frequency, recency, and distance. During evaluation, this coverage-aware controller tracks each cleaner's observed walkable cells, maintenance cells, visit counts $v_t(x)$, and last-visit step $\tau_t(x)$ (defaulting to $-100$ for unvisited cells). The controller always yields to the learned policy whenever pollution is present in the immediate \texttt{CLEAN} beam or newly observed dirt requires attention. On eligible low-opportunity steps, when the immediate beam contains no pollution, the controller may override the learned policy subject to a cumulative budget of $\lfloor p_{\mathrm{int}} L_t \rfloor$ across $L_t$ eligible steps ($p_{\mathrm{int}} \in \{.05, .10, .20, .30\}$). It uses BFS to identify reachable maintenance cells within 12 steps and moves one step toward the cell that maximizes
\begin{equation}
S_t(x) = \frac{\min\{100, t - \tau_t(x)\}}{100} - 0.2 \frac{d_t(x)}{12} + \frac{1}{1 + v_t(x)}
\label{eq:coverage-controller}
\end{equation}
where $d_t(x)$ is the shortest-path distance from the cleaner's current position to cell $x$ through observed walkable cells. The three terms favor cells that have not been visited recently, are nearby, and have been visited less often, respectively.
We average the two evaluation episodes within each training seed before computing paired differences between intervention and baseline. Team-output comparisons include all 30 training seeds; cleaner-entropy comparisons use the 29 seeds containing baseline cleaners. We compute confidence intervals from 5,000 percentile bootstrap resamples of training seeds and $p$-values from two-sided paired sign-flip tests (20,000 permutations).

\subsubsection{Results}

The exploration intervention increases cleaner spatial entropy and team apple output at every tested strength, with larger intervention budgets producing larger mean gains in both outcomes (Table~\ref{tab:rl-coverage-intervention}). At 5\%, cleaner entropy increases by $.0162$ and team output increases by $19.32$ apples, although the output difference does not reach statistical significance ($95\%$ CI $[-.23,37.83]$, $p=.054$). At 10\%, 20\%, and 30\%, the entropy gains rise to $.0372$, $.0475$, and $.0589$, accompanied by output gains of $33.17$, $43.68$, and $52.52$ apples, respectively. All three higher-budget conditions significantly improve output relative to baseline ($p=.003$, $p<.001$, and $p=.007$, respectively). The parallel increases in exploration and output support the claim that encouraging broader cleaner exploration can improve collective performance while learned policies and rewards remain fixed.

\begin{table}[htbp]
\centering\small
\setlength{\tabcolsep}{6pt}
\renewcommand{\arraystretch}{1.2}
\caption{Effects of the exploration intervention in deep RL \textsc{Cleanup} ($\lambda=1$). Changes are relative to the frozen-policy baseline; confidence intervals and $p$-values refer to changes in team apple output.}
\label{tab:rl-coverage-intervention}
\begin{adjustbox}{max width=\linewidth}
\begin{tabular}{@{\extracolsep{\fill}}lrrrr@{}}
\toprule
Intervention & $\Delta$ entropy & $\Delta$ team apples & 95\% CI & $p$ \\
\midrule
5\% & $+.0162$ & $+19.32$ & $[-.23,37.83]$ & $.054$ \\
10\% & $+.0372$ & $+33.17$ & $[12.95,52.77]$ & $.003$ \\
20\% & $+.0475$ & $+43.68$ & $[25.18,61.22]$ & $<.001$ \\
30\% & $+.0589$ & $+52.52$ & $[10.48,84.69]$ & $.007$ \\
\bottomrule
\end{tabular}
\end{adjustbox}
\end{table}

\subsection{GPT-5-mini Exploration Intervention}
\label{app:llm-exploration}

\subsubsection{Experimental Setting}

We conduct this intervention in GPT-5-mini \textsc{Cleanup} under collective incentives ($\lambda=1$). We encourage agents to seek information beyond familiar locations after specialized roles have emerged to test whether sustaining exploration improves team performance. We branch all 25 histories (five environment seeds $\times$ five runs) at round 101 and compare an information-seeking intervention with the matched baseline continuation during Phase 2 (rounds 101--200). In the intervention condition, we add the prompt below to every decision request. Reward objectives, history retention, and the round-200 horizon remain the same as in the baseline continuation. Statistical comparisons use paired $t$-tests and 95\% percentile bootstrap CIs across the 25 matched histories.

\begingroup
\raggedright
\noindent\textbf{Prompt.}\par
\begin{lstlisting}[xleftmargin=0pt,xrightmargin=0pt]
Your current strategy may be effective, but relying only on familiar information can cause you to miss important changes.

Do not repeatedly make decisions based only on the locations and information you already know. Actively seek information from areas you have not checked recently, especially when your current observations become repetitive or provide little new information.

Use what you discover to continually improve how you contribute to the team's success.
\end{lstlisting}

\endgroup

\subsubsection{Results}

The exploration intervention significantly increases spatial entropy for both cleaners and harvesters and improves Phase 2 team apple output, without a statistically detectable change in division of labor (Table~\ref{tab:llm-exploration-intervention}). Relative to the matched baseline continuation, cleaner entropy increases by $.183$ and harvester entropy by $.159$ (both $p<.001$). Team output increases by $12.12$ apples ($95\%$ CI $[5.56,19.16]$, $p=.003$), whereas the change in DoL is small and not statistically significant ($\Delta=-.012$, $p=.757$). The gains in output alongside increased exploration, without a detectable reduction in DoL, are consistent with improving group performance by sustaining exploration in already specialized teams.

\begin{table}[htbp]
\centering\small
\setlength{\tabcolsep}{6pt}
\renewcommand{\arraystretch}{1.2}
\caption{Phase 2 exploration-prompt effects in GPT-5-mini \textsc{Cleanup} ($\lambda=1$). $\Delta$ denotes the intervention outcome minus the matched baseline outcome.}
\label{tab:llm-exploration-intervention}
\begin{adjustbox}{max width=\linewidth}
\begin{tabular}{@{\extracolsep{\fill}}lrrr@{}}
\toprule
Outcome & $\Delta$ & 95\% CI & $p$ \\
\midrule
Team apples & $+12.12$ & $[5.56,19.16]$ & $.003$ \\
Cleaner entropy & $+.183$ & $[.142,.223]$ & $<.001$ \\
Harvester entropy & $+.159$ & $[.115,.201]$ & $<.001$ \\
DoL & $-.012$ & --- & $.757$ \\
\bottomrule
\end{tabular}
\end{adjustbox}
\end{table}

\section{Additional Analysis}
\label{app:additional-analysis}
\label{app:exploration-role-dynamics}

\subsection{Individual-Level Contribution Analysis}
\label{app:individual-association}
\label{app:individual-contribution}

\subsubsection{Experimental Setting}

We examine individual-level associations between spatial exploration and task contribution under collective incentives ($\lambda=1$). For LLM agents, we use all 300 trajectories (four models $\times$ three contexts $\times$ 25 runs). Each observation is one agent in a non-overlapping 20-round window, with entropy and contribution measured within that window. Roles are assigned from the preceding 20-round window using the $.3 / .7$ contribution-share thresholds. We fit separate OLS regressions for maintenance and production, controlling for model, context, and window-time fixed effects. The maintenance outcome counts \texttt{CLEAN} actions with pollution in the pre-action beam; the production outcome is personal apple output. The regressions contain 4,740 maintenance agent-windows from 300 teams and 1,936 production agent-windows from 224 teams, respectively, with standard errors clustered by team trajectory.
For deep RL, each observation is one agent at one training checkpoint, summarizing 100 evaluation episodes of 1,000 steps each. The full panel contains 1,950 agent--checkpoint observations from 150 agents across 30 training seeds and 13 checkpoints. We use the 1,132 observations classified as cleaners from their task contributions at the same checkpoint, following the same role thresholds. The outcome is the fraction of \texttt{CLEAN} attempts that remove pollution, calculated as mean successful cleaning actions divided by mean cleaning attempts across evaluation episodes. We regress this fraction on spatial entropy with agent and checkpoint fixed effects and standard errors clustered by training seed.
For both platforms, 95\% confidence intervals and two-sided $p$-values use CR1 cluster-robust standard errors and a $t$ distribution with $G-1$ degrees of freedom, where $G$ is the number of clusters. Reported coefficients correspond to a $.10$ increase in spatial entropy.

\subsubsection{Results}

Broader individual spatial exploration is associated with greater task contribution in both LLM and deep RL agents. In LLM teams, a $.10$ increase in an agent's spatial entropy is associated with an increase of $+.315$ in effective maintenance actions among maintainers ($95\%$ CI $[.246, .384]$, $p < .001$) and an increase of $+3.124$ units in production output among producers ($95\%$ CI $[2.871, 3.378]$, $p < .001$). In deep RL, a $.10$ increase in cleaner spatial entropy is associated with a $+5.58$ percentage-point increase in the effective \texttt{CLEAN} rate ($95\%$ CI $[2.81, 8.36]$, $p < .001$).

\subsection{Different Exploration Metrics}
\label{app:additional-exploration-metrics}

\subsubsection{Experimental Setting}

To ensure the cleaner--harvester exploration gap is not an artifact of normalization denominators or repeated revisits, we evaluate three complementary metrics in collective-incentive \textsc{Cleanup} across 29 deep RL seeds and all four LLMs (21, 25, 18, and 21 teams containing both roles for GPT-5-mini, GPT-5.6-Luna, MiniMax M3, and DeepSeek V4, respectively):

\begin{enumerate}
\item \textbf{Overall spatial entropy:} Normalized by the logarithm of the total number of reachable cells, $\log(532)$.
\item \textbf{Role-normalized task-relevant entropy:} Computed conditional on visits to each role's target region and normalized by the logarithm of that region's size ($\log(203)$ for cleaning-stance cells; $\log(122)$ for orchard cells).
\item \textbf{First-visit rate:} Unique cells visited divided by the evaluation horizon ($100$ rounds in LLM Phase 1; $1,000$ steps in deep RL).
\end{enumerate}

\subsubsection{Results}

Cleaners explore significantly less than harvesters across every metric and model family. As shown in Table~\ref{tab:additional-exploration-metrics}, cleaners exhibit lower overall spatial entropy, lower role-normalized task-relevant entropy, and lower first-visit rates than harvesters in deep RL and all four LLMs. Notably, the persistence of large gaps under role-normalized entropy (ranging from $-.106$ to $-.226$) confirms that cleaners' narrower search is not merely a geometric byproduct of the river being smaller than the orchard.

\begin{table}[htbp]
\centering\small
\setlength{\tabcolsep}{4pt}
\renewcommand{\arraystretch}{1.2}
\caption{Exploration metrics in \textsc{Cleanup} ($\lambda=1$). C and H denote cleaners and harvesters, respectively.}
\label{tab:additional-exploration-metrics}
\begin{adjustbox}{max width=\linewidth}
\begin{tabular}{@{\extracolsep{\fill}}lrrrrrrrrr@{}}
\toprule
System/model & \multicolumn{3}{c}{Overall entropy} & \multicolumn{3}{c}{Task-relevant entropy} & \multicolumn{3}{c}{First-visit rate} \\
\cmidrule(lr){2-4}\cmidrule(lr){5-7}\cmidrule(lr){8-10}
 & C & H & C $-$ H & C & H & C $-$ H & C & H & C $-$ H \\
\midrule
Deep RL & $.581$ & $.730$ & $-.149$ & $.642$ & $.869$ & $-.226$ & $.095$ & $.162$ & $-.067$ \\
GPT-5-mini & $.286$ & $.429$ & $-.143$ & $.302$ & $.512$ & $-.210$ & $.295$ & $.570$ & $-.275$ \\
GPT-5.6-Luna & $.393$ & $.464$ & $-.071$ & $.329$ & $.529$ & $-.200$ & $.431$ & $.680$ & $-.249$ \\
MiniMax M3 & $.353$ & $.437$ & $-.084$ & $.360$ & $.515$ & $-.155$ & $.406$ & $.638$ & $-.232$ \\
DeepSeek V4 & $.369$ & $.457$ & $-.089$ & $.271$ & $.377$ & $-.106$ & $.383$ & $.604$ & $-.222$ \\
\bottomrule
\end{tabular}
\end{adjustbox}
\end{table}

\subsection{Starting Positions and Role Formation}
\label{app:spawn-role-formation}

\subsubsection{Experimental Setting}

We examine whether starting positions account for role formation in \textsc{Cleanup} using two analyses. First, under collective incentives ($\lambda=1$), we predict roles from initial coordinates using an $L_2$-regularized multinomial logistic classifier (penalty $.01$). We use 30 deep RL training seeds with 100 evaluation episodes per seed, and 25 histories per LLM across five environment seeds. Role labels are based on mean task contributions across evaluation episodes in deep RL and the full 100-round Phase 1 history in LLMs. Leave-one-seed-out cross-validation holds out all agents and episodes from one seed, and predictions are compared with the training-fold majority-role baseline.
Second, we compare the probability of being classified as a cleaner under collective ($\lambda=1$) and individual ($\lambda=0$) incentives after matching exact starting coordinates within each seed: 570 matched strata in deep RL and 25 in GPT-5-mini. Differences are averaged across matched coordinates within each seed. For both analyses, 95\% confidence intervals use 10,000 bootstrap resamples of training seeds in deep RL or environment seeds in LLMs.

\subsubsection{Results}

Position-only prediction improves on the majority baseline for GPT-5.6-Luna, but not for the other systems (Table~\ref{tab:spawn-prediction}). After matching starting coordinates, collective incentives remain associated with higher cleaner probability: $+38.66$ percentage points in deep RL ($95\%$ CI $[32.72,44.54]$) and $+14.4$ percentage points in GPT-5-mini ($95\%$ CI $[5.6,24.8]$). Thus, starting location alone does not account for the observed incentive-related role differences.

\begin{table}[htbp]
\centering\small
\setlength{\tabcolsep}{4pt}
\renewcommand{\arraystretch}{1.2}
\caption{Held-out role prediction from starting position under collective incentives ($\lambda=1$). Gains are relative to the majority-role baseline.}
\label{tab:spawn-prediction}
\begin{adjustbox}{max width=\linewidth}
\begin{tabular}{@{\extracolsep{\fill}}lrrr@{}}
\toprule
System/model & \makecell[r]{Majority\\baseline} & Position only & \makecell[r]{Gain, percentage points\\{}[95\% CI]} \\
\midrule
Deep RL & $54.7\%$ & $54.7\%$ & $0.0\;[0.0,0.0]$ \\
GPT-5-mini & $52.8\%$ & $51.2\%$ & $-1.6\;[-7.2,+4.0]$ \\
GPT-5.6-Luna & $53.6\%$ & $67.2\%$ & $+13.6\;[+8.8,+18.4]$ \\
MiniMax M3 & $69.6\%$ & $69.6\%$ & $0.0\;[0.0,0.0]$ \\
DeepSeek V4 & $52.0\%$ & $48.0\%$ & $-4.0\;[-12.0,0.0]$ \\
\bottomrule
\end{tabular}
\end{adjustbox}
\end{table}

\subsection{Sustained Role-Switching Statistics}
\label{app:sustained-role-switching}

\subsubsection{Experimental Setting}

We analyze collective-incentive \textsc{Cleanup} trajectories ($\lambda=1$): 25 original histories per LLM, with available continuations up to round 200, and 120 control evaluation segments from frozen IPPO policies across 30 training seeds, each containing 100 steps after a 200-step warmup. The analysis unit is an agent--landmark observation, with landmarks spaced 20 rounds (LLMs) or steps (deep RL) apart. At each landmark, we establish the agent's role from its production share, apples divided by apples plus successful cleaning actions, over the preceding 25 rounds or steps: shares at or below $.3$ identify cleaners and shares at or above $.7$ identify harvesters. Mixed or inactive agents are excluded at that landmark. A \textbf{sustained role switch} requires classification as the opposite role, with non-zero task contributions, in both consecutive 10-round or 10-step halves of the subsequent 20-round or 20-step window.

\subsubsection{Results}

Sustained role switches are rare across all five systems (Table~\ref{tab:sustained-role-switching}). In deep RL, cleaners switch to harvesting in $13/607$ eligible windows ($2.1\%$), while harvesters switch to cleaning in $30/905$ windows ($3.3\%$). Both directions remain below $1\%$ in GPT-5-mini and below $4\%$ in each of the other LLMs. Thus, once an initial role is established, agents seldom maintain the opposite role across two consecutive 10-round or 10-step windows.

\begin{table}[htbp]
\centering\small
\setlength{\tabcolsep}{4pt}
\renewcommand{\arraystretch}{1.2}
\caption{Sustained role transitions in \textsc{Cleanup} ($\lambda=1$). Entries give the number of sustained switches divided by the number of eligible agent-windows.}
\label{tab:sustained-role-switching}
\begin{adjustbox}{max width=\linewidth}
\begin{tabular}{@{\extracolsep{\fill}}lrr@{}}
\toprule
System/model & Cleaner $\rightarrow$ Harvester & Harvester $\rightarrow$ Cleaner \\
\midrule
Deep RL & $13/607$ & $30/905$ \\
GPT-5-mini & $2/374$ & $1/242$ \\
GPT-5.6-Luna & $15/457$ & $11/327$ \\
MiniMax M3 & $19/515$ & $3/220$ \\
DeepSeek V4 & $2/161$ & $0/67$ \\
\bottomrule
\end{tabular}
\end{adjustbox}
\end{table}

\section{LLM Experimental Ablations}
\label{app:llm-ablations}

\subsection{Context Windows}
\label{app:llm-context-window}

\subsubsection{Experimental Setting}

We test whether accumulated interaction history contributes to late-stage performance decline in GPT-5-mini \textsc{Cleanup} under collective incentives ($\lambda=1$). From five matched Phase 1 histories (seeds 30--34, repeat 1), we compare context-truncated continuations over rounds 101--200 with the corresponding full-history continuations. At every decision, we reset the conversation context and supply the unchanged system prompt, current observation, and the agent's observations and recorded decisions from the most recent 10 rounds (memory capped at 32,768 bytes). Rewards and minimal reasoning effort remain unchanged. The analysis unit is a matched team history; we compare Phase 2 team apple output using 20,000 matched-history bootstrap resamples for confidence intervals and a two-sided exact paired sign-flip test.

\subsubsection{Results}

Context truncation does not significantly improve Phase 2 output. Teams collect an average of $42.8$ apples with truncated history versus $40.4$ with full history, a paired difference of $+2.40$ apples ($95\%$ CI $[-16.20,17.20]$, $p=.813$). Thus, retaining only recent history yields no statistically detectable improvement in this cohort, although the wide interval reflects uncertainty with only five matched histories.

\subsection{Structured History}
\label{app:llm-history-summary}

\subsubsection{Experimental Setting}

We compare a total of ten Phase 2 continuations in GPT-5-mini \textsc{Cleanup} under collective incentives ($\lambda=1$), pairing structured-summary runs with full-history controls from the same Phase 1 histories. To test whether a compact representation of past interactions improves performance, we reset the conversation context at each decision during rounds 101--200 and replace raw history with a deterministic structured summary. The summary extracts state-action records from the most recent 10 rounds plus up to four earlier rounds containing visible apples or pollution, with the oldest records dropped if needed to meet an 8,192-byte memory cap. The system prompt, current observation, rewards, and minimal reasoning effort remain unchanged. We use the same paired bootstrap and exact sign-flip procedure as in the context-window truncation ablation.

\begingroup
\raggedright
\noindent\textbf{Prompt.}\par
\begin{lstlisting}
Recorded memory from your own earlier observations and decisions. Historical observations may be stale; use the current observation for current conditions. No unobserved locations or teammate intentions have been added.
\end{lstlisting}
\endgroup

\subsubsection{Results}

Team apple output is $3.40$ apples lower with structured summaries than with full history ($\Delta=-3.40$, $95\%$ CI $[-14.40,5.00]$, $p=.750$). The interval includes both decreases and increases in output, so this comparison does not establish a systematic performance change or provide evidence that restructuring history alleviates the late-stage decline.

\subsection{Time Horizon}
\label{app:llm-horizon}

\subsubsection{Experimental Setting}

To test whether agents stop exploring simply because they anticipate the episode ending at round 200, we change the announced horizon from \texttt{Step: 101 / 200} to \texttt{Step: 101 / 300} at round 101 while evaluating performance over the same rounds 101--200 across five matched GPT-5-mini histories (seed 30 repeat 4, and seeds 31--34 repeat 1).

\subsubsection{Results}

Extending the announced time horizon to 300 rounds does not mitigate Phase 2 performance decline. Team output over rounds 101--200 differs by $-1.80$ apples relative to the 200-round baseline ($95\%$ CI $[-20.40, 13.40]$, $p = .875$), showing that the decline is not an end-of-horizon artifact.

\subsection{Extended Phase 2 Incentive Comparison ($\lambda \in \{0, .25, 1\}$)}
\label{app:phase2-incentives}

\subsubsection{Experimental Setting}

We extend individually rewarded ($\lambda=0$) and mixed-incentive ($\lambda=.25$) GPT-5-mini \textsc{Cleanup} teams to 200 rounds while retaining their original rewards and interaction histories. We compare their division of labor and mean individual spatial entropy during Phase 2 (rounds 101--200) with collective-incentive teams ($\lambda=1$), matching trajectories by environment seed and repeat (25 collective--individual pairs and 24 mixed--individual pairs).

\subsubsection{Results}

Stronger specialization and lower exploration under collective and mixed incentives persist into Phase 2 (Table~\ref{tab:phase2-incentive-contrasts}). Relative to individual rewards, collective incentives increase DoL by $.341$ and reduce mean individual spatial entropy by $.071$ (both $p<.001$). Mixed incentives show the same pattern: DoL is $.241$ higher and entropy is $.097$ lower (both $p<.001$). These contrasts indicate that the association between collective incentives, stronger specialization, and narrower exploration extends beyond the first 100 rounds.

\begin{table}[htbp]
\centering\small
\setlength{\tabcolsep}{4pt}
\renewcommand{\arraystretch}{1.2}
\caption{Phase 2 contrasts in GPT-5-mini \textsc{Cleanup}. Differences are relative to matched individual-incentive trajectories ($\lambda=0$); brackets report $95\%$ confidence intervals.}
\label{tab:phase2-incentive-contrasts}
\begin{adjustbox}{max width=\linewidth}
\begin{tabular}{@{\extracolsep{\fill}}lrr@{}}
\toprule
Incentive contrast & \makecell[r]{$\Delta$ DoL\\{}[95\% CI]} & \makecell[r]{$\Delta$ Mean individual\\spatial entropy [95\% CI]} \\
\midrule
\makecell[l]{Collective ($\lambda=1$)\\vs individual ($\lambda=0$)} & \makecell[r]{$+.341\;[.184,.499]$\\$p<.001$} & \makecell[r]{$-.071\;[-.106,-.035]$\\$p<.001$} \\
\makecell[l]{Mixed ($\lambda=.25$)\\vs individual ($\lambda=0$)} & \makecell[r]{$+.241\;[.129,.353]$\\$p<.001$} & \makecell[r]{$-.097\;[-.135,-.060]$\\$p<.001$} \\
\bottomrule
\end{tabular}
\end{adjustbox}
\end{table}

\par\endgroup

\end{document}